\documentclass[10pt]{article}

\usepackage{amsmath}
\usepackage{amsfonts}
\usepackage{amsmath,amssymb}
\usepackage{amssymb, amscd, amsthm}
\usepackage{graphicx}
\usepackage{color}
\usepackage{url}
\usepackage{longtable}
\usepackage{booktabs}
\usepackage{tabularx}
\renewcommand{\arraystretch}{1.3}

\newtheorem{theorem}{Theorem}

\newtheorem{lemma}{Lemma}

\newtheorem{remark}{Remark}
\newtheorem{definition}{Definition}
\usepackage[hidelinks]{hyperref}
\newcommand{\F}{\mathbb F}
\newcommand{\Tr}{\operatorname{Tr}}
\newcommand{\tr}{\operatorname{tr}}

\begin{document}
\title{Differential spectra of four families of locally differentially \(6\)-uniform power functions}

\author{Yuehui Cui, Whan-Hyuk Choi and Jinquan Luo}

\date{}
\maketitle

\begingroup
\renewcommand{\thefootnote}{}
\footnotetext{
Yuehui Cui and Jinquan Luo are with the School of Mathematics
and Statistics \& Hubei Key Laboratory of Mathematical Sciences,
Central China Normal University, Wuhan 430079, China.
Whan-Hyuk Choi is with the Department of Mathematics,
Kangwon National University, 1 Gangwondaehakgil,
Chuncheon 24341, Republic of Korea.
\newline
E-mails: hfcyh1@163.com (Y. Cui),
whchoi@kangwon.ac.kr (W.-H. Choi),
luojinquan@ccnu.edu.cn (J. Luo).
}
\endgroup
\maketitle
{\centering\section*{Abstract}}
 \addcontentsline{toc}{section}{\protect Abstract}
 \setcounter{equation}{0}
 
Let $q=2^m$ with $m\ge3$. We determine the differential spectra of the four power  functions $x^{2q-1}$, $x^{2q^2-1}$, $x^{q-1}$, and $x^{q^2-1}$ over $\F_{q^3}$. The first two functions have differential uniformity $q$, and the other two have differential uniformity $q-2$. Our results also show that all four functions are locally differentially \(6\)-uniform. Our proof combines relative trace coordinates with additive character sums, evaluated by grouping the nonzero elements of relative trace zero according to the one-dimensional $\F_q$-subspaces they span. A known symmetry for the functions $x^{2^t-1}$ then yields the spectra of $x^{q-1}$ and $x^{q^2-1}$. Within each pair, the differential spectra coincide if and only if $3\mid m$. In this case, the two functions in that pair are not CCZ equivalent. 

\noindent\textbf{Keywords:} differential uniformity; differential spectrum; finite field; power function.

\section{Introduction}\label{sec:introduction}
Differential cryptanalysis, introduced by Biham and Shamir \cite{BihamShamir1991}, is a fundamental method for analysing symmetric cryptosystems. Its study has motivated extensive research on the differential properties of the functions used as substitution boxes (S-boxes). Let $p$ be a prime and $n$ a positive integer. For a function $f:\F_{p^n}\to\F_{p^n}$ and $a,b\in\F_{p^n}$, let 
\[
\Delta_f(a,b)=\#\{x\in\F_{p^n}:f(x+a)-f(x)=b\}.
\]
The differential uniformity, introduced by Nyberg~\cite{Nyberg1994}, is
\[
 \Delta_f=\max_{a\in\F_{p^n}^*}\max_{b\in\F_{p^n}}\Delta_f(a,b).
\]
A function with differential uniformity $\Delta_f$ is called \emph{differentially $\Delta_f$-uniform}. In characteristic two, for every $a\ne0$, the solutions occur in distinct pairs $x$ and $x+a$. Hence $\Delta_f(a,b)$ is even for every $a\in\F_{2^n}^*$ and $b\in\F_{2^n}$. Thus the smallest possible differential uniformity is $2$, and functions attaining this value are called \emph{almost perfect nonlinear} (APN). Functions with low differential uniformity are important in the design of S-boxes; they also have connections with coding theory and combinatorics \cite{BCC2010Spectrum,BlondeauCanteautCharpin2011}.

Power functions, also called monomial functions, have received particular attention because of their simple algebraic form and their typically low implementation cost in hardware \cite{BlondeauCanteautCharpin2011,TuEtAl2023,YanLi2026}. Their differential properties can be studied by fixing $a=1$. Indeed, for $f(x)=x^d$ and $a\ne0$, the substitution $x=ay$ gives $f(ay+a)-f(ay)=a^d(f(y+1)-f(y))$. Consequently,
\begin{equation}\label{eq:ds-power-scaling}
\Delta_f(a,b)=\Delta_f(1,b/a^d),\qquad \Delta_f=\max_{b\in\F_{p^n}}\Delta_f(1,b).
\end{equation}
The maximum alone does not specify how often each possible number of solutions occurs. This additional information is recorded by the differential spectrum, studied systematically by Blondeau, Canteaut, and Charpin~\cite{BCC2010Spectrum,BlondeauCanteautCharpin2011}.

\begin{definition}\label{def:spectrum}
Let $f(x)=x^d$ be a power function from $\F_{p^n}$ to $\F_{p^n}$ with differential uniformity $\Delta_f$. For $0\le i\le\Delta_f$, let
\[
\omega_i(f)=\#\{b\in\F_{p^n}:\Delta_f(1,b)=i\}.
\]
The differential spectrum of $f$ is
\[
\mathbb{DS}_f=\{\omega_i(f):0\le i\le\Delta_f\text{ and }\omega_i(f)>0\}.
\]
\end{definition}
We shall use the standard identities \cite{BCC2010Spectrum,BlondeauCanteautCharpin2011}
\begin{equation}\label{eq:ds-elementary-moments}
\sum_i\omega_i(f)=p^n,\qquad\sum_i i\omega_i(f)=p^n.
\end{equation}
The first identity counts all possible values of $b$. For the second, each $x\in\F_{p^n}$ determines exactly one value $b=f(x+1)-f(x)$, so $\sum_b\Delta_f(1,b)=p^n$. Grouping the values of $b$ according to their solution counts gives the second identity. 

Determining a complete differential spectrum is generally more difficult than determining the differential uniformity. Classical examples with known spectra include quadratic power functions, Kasami functions, and the inverse function \cite{BCC2010Spectrum,BlondeauCanteautCharpin2011}. The differential spectrum also has connections with the weight distribution of cyclic codes associated with power functions \cite{BCC2010Spectrum}. These connections provide further motivation for determining complete spectra, including those of functions whose differential uniformity is not small.

The values at $b=0$ and $b=1$ often play a special role for binary power functions. Accordingly, Blondeau, Canteaut, and Charpin \cite{BlondeauCanteautCharpin2011} considered the \emph{restricted differential spectrum}, obtained by restricting $b$ to $\F_{2^n}\setminus\F_2$. They called a power function \emph{locally APN} when $\Delta_f(1,b)\le2$ for every such $b$. Following the notation of Blondeau and Perrin~\cite{BP2014Six}, we use the following definition.

\begin{definition}[\cite{BP2014Six}]\label{def:local-differential-uniformity}
Let $f:\F_{2^n}\to\F_{2^n}$ be a power function, and let $\lambda$ be a positive integer. The function $f$ is called \emph{locally differentially $\lambda$-uniform} if
\[
\Delta_f(1,b)\le\lambda
\qquad\text{for every }b\in\F_{2^n}\setminus\F_2.
\]
\end{definition}

Thus a locally APN power function is locally differentially $2$-uniform. The related notion of a \emph{locally differentially $4$-uniform} power function requires $\Delta_f(1,b)\le4$ for every $b\in\F_{2^n}\setminus\F_2$ \cite{YanLi2026}. These properties describe the differential equation away from $b=0,1$, while the complete differential spectrum also includes the counts at these two elements.

An important family in this setting is $G_t(x)=x^{2^t-1}$ over $\F_{2^n}$, where $1<t<n$. Blondeau, Canteaut, and Charpin \cite[Theorem~1]{BlondeauCanteautCharpin2011} showed that, for $b\ne1$, the solutions of $G_t(x+1)+G_t(x)=b$ are exactly the roots other than $0,1$ of the linearized polynomial \(X^{2^t}+bX^2+(b+1)X.\)
This polynomial induces an $\F_2$-linear map on $\F_{2^n}$, so its roots form a vector space over $\F_2$. Hence, if that space has dimension $r$, the differential equation has $2^r-2$ solutions. They also established a symmetry between the restricted differential spectra for the parameters $t$ and $n-t+1$ \cite[Corollary~2]{BlondeauCanteautCharpin2011}. This symmetry relates several previously studied functions, including the cube function and the inverse function, and allows a spectrum calculation for one parameter to be transferred to another after treating $b=0,1$ separately.

Let $q=2^m$. Over $\F_{q^2}$, the complete spectra of $x^{q-1}$ and $x^{2q-1}$ were determined in \cite[Theorems~7 and~8]{BlondeauCanteautCharpin2011}; both functions are locally APN. Yan and Li~\cite[Theorem~4]{YanLi2026} determined the spectrum of $x^{3q-2}$ over $\F_{q^2}$ for even $m\ge4$ and proved that it is locally differentially $4$-uniform. For a different extension degree, Tu et al. \cite[Theorem~1(iii)]{TuEtAl2023} determined the spectrum of $x^{q^3+q^2+q-1}$ over $\F_{q^4}$, resolving a conjecture on its differential equation.

The functions $x^{2(q-1)+1}$ and $x^{3(q-1)+1}$ over $\F_{q^2}$ are examples of Niho type power functions of the form $x^{s(q-1)+1}$. Niho exponents have been studied extensively in connection with cross-correlation, bent functions, linear codes, and permutation polynomials; see \cite{Li.shu,xiong,XieEtAl2023,xia1,xia2} and the references therein. Several families also have small differential solution counts for $b\notin\F_2$, including the locally APN functions in \cite{XieEtAl2023} and the locally differentially $4$-uniform functions in \cite{YanLi2026}. These results illustrate that the defining field is essential when studying a power function: the same exponent can have different differential properties over different extensions.

In this paper, we study the following four power functions over $\F_{q^3}$, with $j\in\{1,2\}$:
\begin{equation}\label{eq:intro-family}
f_j(x)=x^{2(q^j-1)+1},\qquad g_j(x)=x^{q^j-1}.
\end{equation}
Table~\ref{tab:known-spectra} lists some power functions over $\F_{p^n}$ with known differential spectra, together with their parameter conditions, differential uniformities, and references. The last four rows are the families whose complete spectra are determined here.

\begin{table}[ht]
\centering
\caption{Some power functions $x^d$ with known differential spectra
over $\F_{2^n}$.}
\label{tab:known-spectra}
\small
\setlength{\tabcolsep}{4pt}
\renewcommand{\arraystretch}{1.3}
\begin{tabular}{|c|l|c|c|}
\hline
$d$ & Conditions & $\Delta_{x^d}$ & Reference\\
\hline
$2^n-2$ & $n\ge2$ & $2$ or $4$ & \cite{BCC2010Spectrum,BlondeauCanteautCharpin2011}\\ \hline
$2^t+1$ & $\gcd(t,n)=s$ & $2^s$ & \cite{BCC2010Spectrum}\\ \hline
$2^{2t}-2^t+1$ & $\gcd(t,n)=s$, $n/s$ odd & $2^s$ & \cite{BCC2010Spectrum}\\ \hline
$2^t-1$ & $t\in\{3,n-2\}$, $n\ge6$ & $6$ or $8$ & \cite{BlondeauCanteautCharpin2011}\\ 
\hline
$2^t-1$ & $t=n/2$, even $n\ge6$ & $2^{n/2}-2$ & \cite{BlondeauCanteautCharpin2011}\\ 
\hline
$2^t-1$ & $t=n/2+1$, even $n\ge6$ & $2^{n/2}$ & \cite{BlondeauCanteautCharpin2011}\\ 
\hline
$2^t-1$ & $t\in\{(n-1)/2,(n+3)/2\}$, odd $n\ge7$ & $6$ or $8$ & \cite{BP2014Six}\\ \hline
$2^{3m}+2^{2m}+2^m-1$ & $n=4m$, $m\ge2$ & $2^{n/2}$ & \cite{TuEtAl2023}\\ \hline
$2^{2m}+2^m+1$ & $n=4m$, $m\ge1$ & $4$ & \cite{BCC2010Spectrum,XiongYan2017}\\ \hline
$2^m+2^{(m+1)/2}+1$ & $n=2m$, odd $m\ge5$ & $8$ & \cite{XiongYanYuan2018}\\ \hline
$2^{m+1}+3$ & $n=2m$, odd $m\ge5$ & $8$ & \cite{XiongYanYuan2018}\\ \hline
$\frac{2^m-1}{2^k+1}+1$ & $n=2m$, $\gcd(k,m)=1$, $\gcd(2^k+1,2^m+1)=1$ & $2^{n/2}$ & \cite{XieEtAl2023}\\ \hline
$3\cdot2^m-2$ & $n=2m$, even $m\ge4$ & $2^{n/2}$ & \cite{YanLi2026}\\ \hline
$2^{m+1}-1$ & $n=3m$, $m\ge3$ & $2^{n/3}$ & Theorem~\ref{thm:unified-spectrum}\\ \hline
$2^{2m+1}-1$ & $n=3m$, $m\ge3$ & $2^{n/3}$ & Theorem~\ref{thm:unified-spectrum}\\ \hline
$2^m-1$ & $n=3m$, $m\ge3$ & $2^{n/3}-2$ & Theorem~\ref{cor:symmetric-partners}\\ \hline
$2^{2m}-1$ & $n=3m$, $m\ge3$ & $2^{n/3}-2$ & Theorem~\ref{cor:symmetric-partners}\\ \hline
\end{tabular}
\end{table}

With $n=3m$, the functions $f_1,f_2$ correspond to $t=m+1,2m+1$ in the family $G_t$, whereas $g_1,g_2$ correspond to $t=m,2m$. Blondeau and Perrin~\cite[Theorem~7]{BP2014Six} showed that all four functions are locally differentially $6$-uniform; their Table~2 listed the complete spectrum of this family as undetermined. For $t=m$, partial information on the spectrum had already been obtained in \cite[Theorem~5]{BCC2010ISIT}. We determine the complete spectra by first treating $f_1,f_2$ in a common calculation. Relative trace coordinates separate their differential equations into a quadratic equation over $\F_q$ and an equation on the two-dimensional space of elements of relative trace zero. Grouping the nonzero elements of this space by the one-dimensional $\F_q$-subspaces they span allows us to evaluate the required additive character sums and obtain $\omega_6(f_j)$. The remaining frequencies follow from \eqref{eq:ds-elementary-moments}. We then use the known symmetry $t\mapsto n-t+1$ to obtain the spectra of $g_1,g_2$, treating $b=0,1$ separately.

Our main results are the complete differential spectra in Theorems~\ref{thm:unified-spectrum} and~\ref{cor:symmetric-partners}. They give differential uniformities $q$ for $f_1,f_2$ and $q-2$ for $g_1,g_2$ when $m\ge3$. Within each pair, the differential spectra coincide exactly when $3\mid m$, but the functions in that pair are then not CCZ equivalent. 


Section~\ref{sec:ds-preliminaries} collects the notation and auxiliary results. Section~\ref{sec:ds-main} gives the counting argument and the proofs of the spectra, the comparison under CCZ equivalence. Section~\ref{sec:conclusion} concludes the paper. The detailed proofs of the contributions from lines with independent conjugates and from eigenlines are given in Appendices~\ref{app:independent-conjugates} and~\ref{app:eigenlines}, respectively.


\section{Preliminaries}\label{sec:ds-preliminaries}
Throughout Sections~\ref{sec:ds-preliminaries}
and~\ref{sec:ds-main} and Appendices~\ref{app:independent-conjugates}
and~\ref{app:eigenlines}, let $q=2^m$ with $m\ge2$,
unless a stronger restriction is stated.
For the calculations over $\F_{q^3}$, fix $j\in\{1,2\}$ and write
$x^\sigma=x^{q^j}$. 
We collect the notation used throughout the calculations below.

\begin{tabular}{@{}c l l@{}}
\textbullet & $\F_{q^3},\F_q$ & finite fields with $q^3$ and $q$ elements, respectively.\\
\textbullet &$f_j,g_j$ & $f_j(x)=x^{2q^j-1}$, $g_j(x)=x^{q^j-1}$, $(x\in\F_{q^3},\ j=1,2)$.\\
\textbullet &$\sigma,\ x^\sigma$ & $\sigma(x)=x^\sigma=x^{q^j}$, $x^{\sigma^2}=x^{q^{2j}}$, $(x\in\F_{q^3},\ j=1,2)$.\\
\textbullet &$\Tr,\ \tr$ & traces from $\F_{q^3}$ to $\F_q$ and from $\F_q$ to $\F_2$.\\
\textbullet &$W$ & $W=\{w\in\F_{q^3}:w+w^q+w^{q^2}=0\}=\ker\Tr$.\\
\textbullet &$\psi(t),\ \sqrt t$ & $\psi(t)=(-1)^{\tr(t)}$ and the unique square root of $t\in\F_q$.\\
\textbullet &$I_j$ & $I_j=1$ if $jm\equiv1\pmod3$, and $0$ otherwise.\\
\textbullet &$H_{\beta}(w)$ & $H_{\beta}(w)=\beta w^2+(\beta w^2)^\sigma+w^2$, for $\beta\in\F_{q^3}$ and $w\in W$.\\
\textbullet &$E_{\beta}$ & $E_{\beta}=\{w\in W:H_{\beta}(w)=w\}$.\\
\textbullet &$\beta(w,t)$ & $\beta(w,t)=\frac{(w^\sigma)^2+w^\sigma+t}{w^2}$, for $w\in  W\setminus\{0\}$ and $t\in\F_q$.\\
\end{tabular}
\smallskip

For $t\in\F_q$, $\tr(t)=t+t^2+\cdots+t^{2^{m-1}}$ and $\psi(t)=(-1)^{\tr(t)}$. We recall the following standard identities without proof~\cite[Chapters~2 and~5]{LidlNiederreiter1997}. Character values and their sums are ordinary integers.

The map $\tr:\F_q\to\F_2$ is a nonzero linear map over $\F_2$. For $u,v,\gamma\in\F_q$,
\begin{equation}\label{eq:ds-character-properties}
\psi(u+v)=\psi(u)\psi(v),\qquad \psi(u^2)=\psi(u),\qquad \psi(\gamma u^2)=\psi(\sqrt\gamma\,u).
\end{equation}
For $\beta\in\F_q$,
\begin{equation}\label{eq:ds-orthogonality}
\sum_{t\in\F_q}\psi(\beta t)=
\begin{cases}q,&\beta=0,\\0,&\beta\ne0,\end{cases}
\qquad
\sum_{t\in\F_q^*}\psi(\beta t)=
\begin{cases}q-1,&\beta=0,\\-1,&\beta\ne0.
\end{cases}
\end{equation}
Finally, for every $t\in\F_q$,
\begin{equation}\label{eq:ds-quadratic-count}
\#\{r\in\F_q:r^2+r=t\}=1+\psi(t).
\end{equation}

The automorphism $\sigma$ has order three and fixed field $\F_q$. For every $t\in\F_q$, one has $\Tr(t)=t+t+t=t$. Thus every element of $\F_q$ is the trace of an element of $\F_{q^3}$. The trace map is $\F_q$-linear, with a three-dimensional domain and a one-dimensional image, so its kernel has dimension $3-1=2$. Moreover, an element $t\in\F_q$ belongs to that kernel only when $t=\Tr(t)=0$. Consequently,
\begin{equation}\label{eq:ds-trace-zero-space}
 \dim_{\F_q}W=2,\qquad W\cap\F_q=\{0\}.
\end{equation}
Trace is invariant under $\sigma$ and commutes with squaring, so $W$ is stable under both operations. Explicitly, this means that applying $\sigma$ or squaring to a vector of $W$ produces another vector of $W$: if $w\in W$, then
\[
\Tr(w^\sigma)=\Tr(w)=0,\qquad\Tr(w^2)=\Tr(w)^2=0,
\]
and hence $w^\sigma,w^2\in W$. We will use
\begin{equation}\label{eq:ds-sigma-trace}
\Tr(x)=x+x^\sigma+x^{\sigma^2},\qquad w^{\sigma^2}=w+w^\sigma\quad(w\in W).
\end{equation}

We next collect several elementary lemmas used in the counting argument. The first expresses an element of $\F_{q^3}$ by one coordinate in $\F_q$ and one in $W$. In Section~\ref{sec:ds-main}, we will use these coordinates to rewrite the differential equation
\[
(x+1)^{2q^j-1}+x^{2q^j-1}=b,\qquad b\in\F_{q^3}\setminus\{1\},
\]
as an equation over $\F_q$ and an equation on $W$.
\begin{lemma}\label{lem:trace-coordinates}
The map
\begin{equation}\label{eq:trace-bijection}
 x\longmapsto \bigl(\Tr(x),x^\sigma+x\bigr)
\end{equation}
is a bijection from $\F_{q^3}$ to $\F_q\times W$. Its inverse is $(s,w)\mapsto s+w^\sigma$.
\end{lemma}
\begin{proof}
First, $\Tr(x^\sigma+x)=0$, so the second coordinate does lie in $W$. If $s=\Tr(x)$ and $w=x^\sigma+x$, then
\[
s+w^\sigma=x+x^\sigma+x^{\sigma^2}+x^{\sigma^2}+x^\sigma=x.
\]
Conversely, take any $s\in\F_q$ and $w\in W$. For $x=s+w^\sigma$,
\[
\Tr(x)=s+\Tr(w^\sigma)=s,\qquad x^\sigma+x=w^{\sigma^2}+w^\sigma=w
\]
by \eqref{eq:ds-sigma-trace}. Thus every coordinate pair comes from exactly one $x$.
\end{proof}
For a map $H:V\to V$, a vector $y\in V$ satisfying $H(y)=y$ is called a fixed vector of $H$. The next lemma bounds the number of such vectors. If one nonzero solution $w$ is already known, it also gives an explicit formula for the number of solutions other than $0,w$.
\begin{lemma}
\label{lem:elementary-fixed-points}
Let $V$ have dimension two over $\F_q$, and suppose that $H:V\to V$ is additive with $H(ry)=r^2H(y)$ for $r\in\F_q$. The solutions of $H(y)=y$ form an $\F_2$-space of size $1$, $2$, or $4$. If $H(w)=w$ with $w\ne0$, choose $v$ so that $w,v$ is a basis and write $H(v)=uw+zv$. Then
\begin{equation}\label{eq:elementary-other-fixed}
 \#\{y\in V\setminus\{0,w\}:H(y)=y\}
 =\begin{cases}0,&z=0,\\1+\psi(u/z^2),&z\ne0.\end{cases}
\end{equation}
\end{lemma}
\begin{proof}
Additivity gives $H(0)=0$ and closure of the solutions under addition, so they form a vector space over $\F_2$. If $0$ is its only element, the assertion about size follows. Otherwise choose a nonzero solution $w$. Take any $v$ that is not a scalar multiple of $w$. A general vector is uniquely $y=rw+sv$ with $r,s\in\F_q$. Then
\[ H(y)=r^2w+s^2(uw+zv).\]
Comparing the two coordinates of $H(y)$ with those of $y$ gives
\begin{equation}\label{eq:ds-fixed-coordinate-system}
 r^2+us^2=r,\qquad zs^2=s.
\end{equation}
There are three cases.
\begin{itemize}
\item If $s=0$, then $r^2=r$, so $r=0$ or $1$. These give exactly the solutions $0,w$ among the scalar multiples of $w$.
\item If $s\ne0$ and $z=0$, the second equation would give $s=0$. There are no additional solutions.
\item If $s\ne0$ and $z\ne0$, division by $s$ gives $s=1/z$. The first equation reduces to $r^2+r=u/z^2$, with $1+\psi(u/z^2)$ solutions by \eqref{eq:ds-quadratic-count}. Each yields a distinct vector and none is $0$ or $w$, since its $v$-coordinate is nonzero.
\end{itemize}
Thus the two known solutions are accompanied by either zero or two more. This proves both assertions.
\end{proof}
The next lemma gives an elementary identity that will be used to count the values of $b$ for which the differential equation has exactly six solutions.
\begin{lemma}\label{lem:elementary-weight}
Let $V$ be a vector space over $\F_2$ with $|V|\in\{1,2,4\}$, and let $\lambda:V\to\F_2$ be linear. A nonzero $\lambda$ has $|V|/2$ zeros. Moreover,
\begin{equation}\label{eq:elementary-weight}
(|V|-2)\sum_{w\in V\setminus\{0\}} \bigl(1+3(-1)^{\lambda(w)}\bigr)
=\begin{cases}
24, &|V|=4\text{ and }\lambda=0,\\
0,  &\text{otherwise}.
\end{cases}
\end{equation}
Here $\lambda=0$ means that the map is identically zero.
\end{lemma}
\begin{proof}
If $\lambda$ is nonzero, its image is all of $\F_2$ and therefore has dimension one over $\F_2$. The rank--nullity theorem gives
\[
\dim_{\F_2}\ker\lambda=\dim_{\F_2}V-1.
\]
Consequently, the number of zeros of $\lambda$ is
\[
|\ker\lambda|=2^{\dim_{\F_2}V-1}=\frac{|V|}{2}.
\]

If $|V|=1$, the sum in \eqref{eq:elementary-weight} is empty. If $|V|=2$, the factor $|V|-2$ is zero. Both cases therefore give zero, regardless of the map. Suppose that $|V|=4$. When $\lambda=0$, all three nonzero vectors have sign $1$, and the expression is $2\cdot3\cdot(1+3)=24$. When $\lambda$ is nonzero, its kernel consists of zero and one nonzero vector. The signs on the other two nonzero vectors are $-1$. The expression then equals \[2\bigl((1+3)+(1-3)+(1-3)\bigr)=0.\] This proves every case of the identity.
\end{proof}

The last two elementary lemmas concern cubics. The first explains the congruence condition that appears in the main theorem. The second will exclude a zero coefficient in a character sum.

\begin{lemma}\label{lem:binary-cubic}
The polynomial $X^3+X+1$ is irreducible over $\F_2$. If $\theta$ is one of its roots, its three roots are the distinct elements $\theta,\theta^2,\theta^4\in\F_8$, and \(\theta+\theta^2+\theta^4=0.\) For every nonnegative integer $k$,
\begin{equation}\label{eq:binary-cubic-frobenius}
\theta^{2^k}=\theta\iff k\equiv0\pmod3,
\qquad
\theta^{2^k}=\theta^2\iff k\equiv1\pmod3.
\end{equation}
In particular, these roots lie in $\F_{q^3}$ for every $m$, and they lie in $\F_q$ exactly when $3\mid m$.
\end{lemma}
\begin{proof}
The cubic has no root in $\F_2$, hence is irreducible there. A root $\theta$ generates $\F_8$, so the square map cycles through the three distinct roots $\theta,\theta^2,\theta^4$. Therefore its $k$th iterate fixes $\theta$ exactly when $k\equiv0\pmod3$, and sends it to $\theta^2$ exactly when $k\equiv1\pmod3$. Also, multiplying $\theta^3+\theta+1=0$ by $\theta$ gives $\theta^4+\theta^2+\theta=0$. Taking $k=3m$ and $k=m$ proves the last two field assertions.
\end{proof}

\begin{lemma}\label{lem:cubic-coefficient}
Let $c\in\F_q^*$, and suppose that $X^3+cX+c$ is irreducible over $\F_q$. Then
\begin{equation}\label{eq:cubic-nonzero-coefficient}
\frac{z+\sqrt c}{c}+\frac1{z^2}\ne0 \qquad\text{for every }z\in\F_q^*.
\end{equation}
\end{lemma}
\begin{proof}
Suppose that \(\frac{z+\sqrt c}{c}+\frac1{z^2}=0\) for some $z\in\F_q^*$. Multiplication by the nonzero element $cz^2$ would give $z^3+\sqrt c\,z^2+c=0$. Squaring this equality in characteristic two gives $z^6+cz^4+c^2=0$. Since $z,c\in\F_q^*$, the element $c/z^2$ belongs to $\F_q$, and
\[
\left(\frac c{z^2}\right)^3+c\left(\frac c{z^2}\right)+c=\frac c{z^6}\bigl(z^6+cz^4+c^2\bigr)=0.
\]
It would be a root of $X^3+cX+c$ in $\F_q$. This contradicts the assumption that $X^3+cX+c$ is irreducible over $\F_q$, since an irreducible polynomial of degree three cannot have a root in $\F_q$.
\end{proof}

To obtain the spectra of $g_1,g_2$ from those of $f_1,f_2$, we shall use the following symmetry of Blondeau, Canteaut and Charpin \cite[Corollary~2]{BlondeauCanteautCharpin2011}, restated by Blondeau and Perrin~\cite[Theorem~1]{BP2014Six}.

\begin{lemma}\label{lem:symmetry}
Let $1<t<n$, $s=n-t+1$, and put $G_u(x)=x^{2^u-1}$ on $\F_{2^n}$ for $u=t,s$. For every integer $i\ge0$,
\[
 \#\{b\in\F_{2^n}\setminus\F_2:\Delta_{G_s}(1,b)=i\} =\#\{b\in\F_{2^n}\setminus\F_2:\Delta_{G_t}(1,b)=i\}.
\]
Furthermore,
\[
 \Delta_{G_s}(1,0)=\Delta_{G_t}(1,1)-2=2^{\gcd(t-1,n)}-2, \quad \Delta_{G_s}(1,1)=\Delta_{G_t}(1,0)+2=2^{\gcd(t,n)}.
\]
\end{lemma}

\section{Main results}\label{sec:ds-main}
We first determine the differential spectrum of $f_j(x)=x^{2q^j-1}$ over $\F_{q^3}$. Lemma~\ref{lem:ds-reduction} shows that the equation $f_j(x+1)+f_j(x)=b$ has exactly $q$ solutions when $b=1$ and has $0$, $2$, or $6$ solutions for every $b\ne1$. For $m\ge2$, the four possible indices $0,2,6,q$ are distinct, and the frequency $\omega_q(f_j)$ is therefore $1$. The two identities in \eqref{eq:ds-elementary-moments} then leave only one of $\omega_0(f_j),\omega_2(f_j),\omega_6(f_j)$ to determine. We shall calculate $\omega_6(f_j)$ and obtain the other two frequencies from those identities. After determining the spectra of $f_1,f_2$, we apply Lemma~\ref{lem:symmetry} to determine the spectra of $g_j(x)=x^{q^j-1}$.

For $\beta\in\F_{q^3}$ define, on $W$,
\begin{equation}\label{eq:ds-auxiliary-maps}
 H_{\beta}(w)=\beta w^2+(\beta w^2)^\sigma+w^2,\qquad E_{\beta}=\{w\in W:H_{\beta}(w)=w\}.
\end{equation}
The parameter $\beta$ will be related to $b$ by $\beta=(b+1)^{-1}$ for $b\ne1$.

\begin{lemma}\label{lem:ds-reduction}
For every $\beta\in\F_{q^3}$, one has $|E_{\beta}|\in\{1,2,4\}$. For $f_j(x)=x^{2q^j-1}$, where $j\in\{1,2\}$,
\[
\Delta_{f_j}(1,1)=q, \qquad \Delta_{f_j}(1,b)\in\{0,2,6\}\quad\text{for }b\ne1.
\]
\end{lemma}

\begin{proof}
\noindent\textbf{Step 1: transform the differential equation.} The points $x=0,1$ both give differential value $1$. If $x\notin\{0,1\}$, the identity $(x+1)^{2q^j}=x^{2q^j}+1$ gives
\begin{equation}\label{eq:ds-derivative-reduction}
f_j(x+1)+f_j(x)=\frac{x^{2q^j}+1}{x+1}+\frac{x^{2q^j}}x=\frac{x^{2q^j}+x}{x^2+x}=1+\frac{(x^\sigma+x)^2}{x^2+x}.
\end{equation}
The denominator is nonzero under the present restriction on $x$. Thus the differential value equals $1$ precisely when $x^\sigma=x$. Since the fixed field of $\sigma$ is $\F_q$, and the points $0,1$ are already included in that field, this proves $\Delta_{f_j}(1,1)=q$.

Fix $b\ne1$ and set $\beta=(b+1)^{-1}$. The points $x=0,1$ cannot solve $f_j(x+1)+f_j(x)=b$. For all other $x$, \eqref{eq:ds-derivative-reduction} shows that this differential equation is equivalent to
\[
 (b+1)(x^2+x)=(x^\sigma+x)^2.
\]
Here multiplication by $x^2+x$ is reversible because $x\notin\{0,1\}$. Dividing by $b+1\ne0$ now gives the equivalent equation
\begin{equation}\label{eq:ds-linearized-differential-equation}
x^2+x=\beta(x^\sigma+x)^2,\qquad x\notin\{0,1\}.
\end{equation}

Use Lemma~\ref{lem:trace-coordinates} to write $w=x^\sigma+x$, $s=\Tr(x)$ and $x=s+w^\sigma$. Since $(s+w^\sigma)^2=s^2+(w^\sigma)^2$, substitution gives
\begin{equation}\label{eq:ds-coordinate-equation}
s^2+s=\beta w^2+(w^\sigma)^2+w^\sigma.
\end{equation}
The left side belongs to $\F_q$. An element of $\F_{q^3}$ belongs to $\F_q$ exactly when its sum with its $\sigma$-conjugate is zero. For the right side of \eqref{eq:ds-coordinate-equation}, this sum is
\begin{equation*}
(\beta w^2)^\sigma+\beta w^2+(w^{\sigma^2})^2+(w^\sigma)^2+w^{\sigma^2}+w^\sigma=(\beta w^2)^\sigma+\beta w^2+w^2+w=H_{\beta}(w)+w,
\end{equation*}
because $w^{\sigma^2}+w^\sigma=w$. Consequently
\begin{equation}\label{eq:ds-fixed-point-equivalence}
\beta w^2+(w^\sigma)^2+w^\sigma\in\F_q\quad\Longleftrightarrow\quad H_{\beta}(w)=w .
\end{equation}
For $w=0$, the two choices $s=0,1$ yield precisely the excluded values $x=0,1$. For every other $w\in E_{\beta}$, \eqref{eq:ds-quadratic-count} counts the possible $s$. Distinct pairs $(s,w)$ give distinct elements $x$, hence
\begin{equation}\label{eq:ds-delta-from-fixed-points}
\Delta_{f_j}(1,b)=\sum_{w\in E_{\beta}\setminus\{0\}}\bigl(1+\psi(\beta w^2+(w^\sigma)^2+w^\sigma)\bigr).
\end{equation}

\noindent\textbf{Step 2: determine the possible sizes of $E_{\beta}$.} For $w\in W$, the trace of $\beta w^2+(\beta w^2)^\sigma$ is zero and $\Tr(w^2)=\Tr(w)^2=0$. Thus $H_{\beta}$ takes $W$ into $W$. It is additive, and $H_{\beta}(rw)=r^2H_{\beta}(w)$ for $r\in\F_q$ because $r^\sigma=r$ for every $r\in\F_q$ (and hence $(r^2)^\sigma=r^2$). Lemma~\ref{lem:elementary-fixed-points} now shows that $E_{\beta}$ is an $\F_2$-space of size $1$, $2$, or $4$.

\noindent\textbf{Step 3: count the solutions.}
The map
\[
w\longmapsto \tr\bigl(\beta w^2+(w^\sigma)^2+w^\sigma\bigr) \qquad(w\in E_{\beta})
\]
is defined by \eqref{eq:ds-fixed-point-equivalence}. It is $\F_2$-linear because squaring, $\sigma$, and the absolute trace are additive. By \eqref{eq:ds-delta-from-fixed-points}, each nonzero element of its kernel gives two solutions $x$, and every other $w$ gives none. If the map is zero the kernel is all of $E_{\beta}$; otherwise the kernel has $|E_{\beta}|/2$ elements. After removing $w=0$, the possibilities are as follows.
\begin{center}
\begin{tabular}{@{}c c c c@{}}
\toprule
$|E_{\beta}|$ & The displayed $\F_2$-linear map & Nonzero elements in its kernel & $\Delta_{f_j}(1,b)$\\
\midrule
1 & zero & 0 & 0\\
2 & zero & 1 & 2\\
2 & nonzero & 0 & 0\\
4 & zero & 3 & 6\\
4 & nonzero & 1 & 2\\
\bottomrule
\end{tabular}
\end{center}
In particular, a count of six occurs exactly in the fourth row.
\end{proof}

We now count the elements $b$ described by the fourth row of the table. To reorganize this count, fix a nonzero vector $w\in W$ and ask which parameters $\beta\in\F_{q^3}$ make $w$ a fixed vector of $H_\beta$. By \eqref{eq:ds-fixed-point-equivalence}, the condition is \(\beta w^2+(w^\sigma)^2+w^\sigma\in\F_q.\) For every admissible $\beta$, denote this element of $\F_q$ by $t$; thus
\[
 t=\beta w^2+(w^\sigma)^2+w^\sigma.
\]
Since $w\ne0$, we can divide by $w^2$ and solve for $\beta$, obtaining \(\beta=\frac{(w^\sigma)^2+w^\sigma+t}{w^2}.\) We therefore define
\begin{equation}\label{eq:ds-a-t-definition}
\beta(w,t)=\frac{(w^\sigma)^2+w^\sigma+t}{w^2},\qquad w\in W\setminus\{0\},\quad t\in\F_q.
\end{equation}
Conversely, for any $t\in\F_q$, substitution of $\beta(w,t)$ gives
\[
\beta(w,t)w^2+(w^\sigma)^2+w^\sigma=t\in\F_q,
\] 
so \eqref{eq:ds-fixed-point-equivalence} implies $H_{\beta(w,t)}(w)=w$. Different choices of $t$ give different parameters. Indeed, if $t_1,t_2\in\F_q$ and $t_1\ne t_2$, then \(\beta(w,t_1)-\beta(w,t_2)=\frac{t_1-t_2}{w^2}\ne0.\) Thus $t$ ranges over $\F_q$ and parametrizes exactly once all $\beta$ for which the fixed nonzero vector $w$ belongs to $E_\beta$.

Here $t$ is the \emph{right side} of \eqref{eq:ds-coordinate-equation}, whereas $s=\Tr(x)$ is the trace coordinate of a possible solution $x$. With $w$ and $\beta$ fixed, that equation becomes $s^2+s=t$. We first allow every $t\in\F_q$ in order to list all admissible parameters $\beta$; the separate question of whether $s$ exists is answered by \eqref{eq:ds-quadratic-count}, which gives $1+\psi(t)$ choices for $s$. In particular, $t$ and $s$ play different roles. For such a parameter, $0$ and $w$ already belong to $E_{\beta(w,t)}$; thus $|E_{\beta(w,t)}|-2$ counts the other solutions of $H_{\beta(w,t)}(y)=y$.

\begin{lemma}\label{lem:ds-weighted-count}
For $j=1,2$,
\begin{equation}\label{eq:ds-weighted-count}
\omega_6(f_j)=\frac{1}{24}\sum_{w\in W\setminus\{0\}}\sum_{t\in\F_q}(1+3\psi(t))\bigl(|E_{\beta(w,t)}|-2\bigr).
\end{equation}
\end{lemma}
\begin{proof}
For $b\ne1$, Lemma~\ref{lem:ds-reduction} shows that $\Delta_{f_j}(1,b)$ is $0$, $2$, or $6$. Thus
\[
\Delta_{f_j}(1,b)\bigl(\Delta_{f_j}(1,b)-2\bigr)
=\begin{cases}24,&\Delta_{f_j}(1,b)=6,\\0,&\Delta_{f_j}(1,b)=0\text{ or }2.
\end{cases}
\]
The differential equation at $b=1$ has $q$ solutions, and $q$ is never $6$. Hence
\begin{equation}\label{eq:ds-six-selector}
24\omega_6(f_j) =\sum_{b\ne1}\Delta_{f_j}(1,b)\bigl(\Delta_{f_j}(1,b)-2\bigr).
\end{equation}

Fix such a $b$ and write $\beta=(b+1)^{-1}$. We claim that
\begin{equation}\label{eq:ds-selector-identity}
\Delta_{f_j}(1,b)\bigl(\Delta_{f_j}(1,b)-2\bigr)
=(|E_{\beta}|-2)\sum_{w\in E_{\beta}\setminus\{0\}}
                    \bigl(1+3\psi(\beta w^2+(w^\sigma)^2+w^\sigma)\bigr).
\end{equation}
To verify it, apply Lemma~\ref{lem:elementary-weight} with $V=E_{\beta}$ and $\lambda(w)=\tr(\beta w^2+(w^\sigma)^2+w^\sigma)$. The proof of Lemma~\ref{lem:ds-reduction} shows that the differential equation has six solutions exactly when $|E_{\beta}|=4$ and this linear map is zero. In that case both sides of \eqref{eq:ds-selector-identity} equal $24$. In every other case, the left side is zero because the differential equation has zero or two solutions, and the identity in Lemma~\ref{lem:elementary-weight} makes the right side zero as well.

As $b$ ranges over $\F_{q^3}\setminus\{1\}$, the parameter $(b+1)^{-1}$ ranges bijectively over $\F_{q^3}^*$. We may include $\beta=0$ in the resulting sum: $H_0(w)=w^2$, and $w^2=w$ forces $w=0$ or $1$. Since $\Tr(1)=1$, the vector $1$ does not lie in $W$, so $E_0=\{0\}$ and its inner sum is empty. Consequently, \eqref{eq:ds-six-selector} and \eqref{eq:ds-selector-identity} give
\begin{align*}
24\omega_6(f_j)
&=\sum_{\beta\in\F_{q^3}}\sum_{w\in E_{\beta}\setminus\{0\}}
(|E_{\beta}|-2)\bigl(1+3\psi(\beta w^2+(w^\sigma)^2+w^\sigma)\bigr)\\
&=\sum_{w\in W\setminus\{0\}}\sum_{\substack{\beta\in\F_{q^3}\\w\in E_{\beta}}}
(|E_{\beta}|-2)\bigl(1+3\psi(\beta w^2+(w^\sigma)^2+w^\sigma)\bigr)\\
&=\sum_{w\in W\setminus\{0\}}\sum_{t\in\F_q}
(|E_{\beta(w,t)}|-2)(1+3\psi(t)).
\end{align*}

The second equality merely reverses the order of two finite sums. For the third equality we use the following bijective parametrization. For a fixed nonzero $w$, condition \eqref{eq:ds-fixed-point-equivalence} says that $w\in E_{\beta}$ precisely when $\beta w^2+(w^\sigma)^2+w^\sigma$ belongs to $\F_q$. Writing this element as $t$ gives the unique parameter $\beta=\beta(w,t)$. Different $t$ give different $\beta$, since the coefficient $1/w^2$ is nonzero. Also $\beta(w,t)w^2+(w^\sigma)^2+w^\sigma=t$. Therefore the inner sum is exactly
\[
\sum_{t\in\F_q}(|E_{\beta(w,t)}|-2)(1+3\psi(t)),
\]
which proves \eqref{eq:ds-weighted-count} after division by $24$.
\end{proof}

For each $(w,t)$ in this sum, extend $w$ to a basis $w,v$ of $W$ and write $H_{\beta(w,t)}(v)=uw+zv$. Since $H_{\beta(w,t)}(w)=w$, Lemma~\ref{lem:elementary-fixed-points} gives
\begin{equation}\label{eq:ds-extra-fixed-points}
|E_{\beta(w,t)}|-2=\begin{cases}0,&z=0,\\1+\psi(u/z^2),&z\ne0.\end{cases}
\end{equation}

Our remaining task is to evaluate the double sum in \eqref{eq:ds-weighted-count}. Its outer variable runs through the $q^2-1$ nonzero vectors $w$ of $W$, while its inner variable runs through $t\in\F_q$. By \eqref{eq:ds-extra-fixed-points}, for each pair $(w,t)$ we need the two coordinates $u,z$ of $H_{\beta(w,t)}(v)$. To choose $v$ consistently, and to reuse the same calculation for scalar multiples of $w$, we group these nonzero vectors according to the line they span.

More precisely, a \emph{line} in $W$ is a one-dimensional $\F_q$-subspace
\[
\ell=\F_q w=\{Bw:B\in\F_q\},\qquad w\in W\setminus\{0\}.
\]
A \emph{generator} of $\ell$ means any nonzero vector whose $\F_q$-span is $\ell$. Thus $w$ itself is a generator, and so is every $Bw$ with $B\in\F_q^*$. Once one generator $\theta$ is fixed, each nonzero vector on the line is uniquely $B\theta$ with $B\in\F_q^*$. This use of \emph{generator} refers to the vector-space span over $\F_q$.

Two nonzero vectors determine the same line precisely when one is an $\F_q$-multiple of the other. Distinct lines meet only at zero, so it is $W\setminus\{0\}$ that is partitioned into the $q+1=(q^2-1)/(q-1)$ disjoint sets $\ell\setminus\{0\}$. We will compute the sum on each line and then add these $q+1$ sums.

The choice of a second basis vector depends on how $\sigma$ acts on the line. Its conjugate is $\sigma(\ell)=\F_q w^\sigma$ because $\sigma$ fixes the scalars. There are two possibilities:
\begin{itemize}
\item If $\sigma(\ell)=\ell$, we call $\ell$ an \emph{eigenline}. Then $w^\sigma=\rho w$ for some $\rho\in\F_q^*$, and every nonzero multiple of $w$ satisfies the same equation with the same $\rho$.
\item If $\sigma(\ell)\ne\ell$, then $w^\sigma$ is not an $\F_q$-multiple of $w$. Thus $w,w^\sigma$ are linearly independent over $\F_q$ and form a basis of $W$. We refer to this as a \emph{line with independent conjugates}.
\end{itemize}
These descriptions concern the one-dimensional subspace and therefore do not depend on the choice of its generator. On a line with independent conjugates we may take $v=w^\sigma$; on an eigenline a different second basis vector will be needed. This is why the two types of line are counted and treated separately below. The next lemma counts the lines of each type and chooses a unique generator for each line with independent conjugates.
\begin{lemma}
\label{lem:ds-lines}
The space $W$ has $q+1$ lines, of which $1+(-1)^m$ are eigenlines and $q-(-1)^m$ have independent conjugates. Each line with independent conjugates has a unique generator $\theta$ and a unique $\alpha\in\F_q$ satisfying
\begin{equation}\label{eq:ds-generator-equation}
\theta^\sigma=\theta^2+\alpha\theta.
\end{equation}
For $c=\alpha^2+\alpha+1$, one has $c\ne0$, and $X^3+cX+c$ is the minimal polynomial of $\theta$ over $\F_q$. Exactly $3I_j$ of these lines have $\alpha=0$.
\end{lemma}
\begin{proof}
\noindent\textbf{Step 1: identify the eigenlines.} Each line contains $q-1$ nonzero vectors, and distinct lines intersect only in zero. Their total number is therefore $(q^2-1)/(q-1)=q+1$. If $w^\sigma=\rho w$ for $w\ne0$ and $\rho\in\F_q$, then
\[
0=w+w^\sigma+w^{\sigma^2}=(1+\rho+\rho^2)w.
\]
Thus $\rho^2+\rho+1=0$. Its roots are the nontrivial cube roots of unity, so they lie in $\F_q$ exactly when $3\mid q-1$. Since $2\equiv-1\pmod3$, this happens precisely when $m$ is even.

For odd $m$, there are no eigenlines. Suppose that $m$ is even, and denote the two distinct roots by $\rho,\rho^2$. They satisfy $\rho+\rho^2=1$ and $\rho^3=1$. The existence of these two possible eigenvalues does not yet show that the corresponding lines exist. We next prove that both eigenspaces are nonzero and have dimension one.

Here $\sigma$ is an $\F_q$-linear map on $W$. For a scalar $\rho$, the set 
\[\{y\in W:y^\sigma=\rho y\}\] 
is its \emph{$\rho$-eigenspace}; it is a subspace because the displayed equation is linear over $\F_q$. Any nonzero vector in this subspace is a \emph{$\rho$-eigenvector}. The scalar $\rho$ is an eigenvalue when such a nonzero vector exists.

To find these subspaces, we use $w^{\sigma^2}=w+w^\sigma$. It suggests considering $w^\sigma+\rho^2w$: applying $\sigma$ and then replacing $w^{\sigma^2}$ will give $\rho$ times the same expression. Interchanging $\rho$ and $\rho^2$ gives the other candidate. These two expressions add to $w$, since $\rho+\rho^2=1$. Thus, for every $w\in W$, we have the decomposition
\[
w=(w^\sigma+\rho^2w)+(w^\sigma+\rho w).
\]
The first summand belongs to the $\rho$-eigenspace (and may be zero), because
\[
(w^\sigma+\rho^2w)^\sigma=w^{\sigma^2}+\rho^2w^\sigma=w+(1+\rho^2)w^\sigma=w+\rho w^\sigma=\rho(w^\sigma+\rho^2w).
\]
Interchanging $\rho$ and $\rho^2$ proves that the second summand belongs to the $\rho^2$-eigenspace. The two eigenspaces therefore span $W$, so at least one is nonzero. If $w$ is a nonzero $\rho$-eigenvector, then $(w^2)^\sigma=\rho^2w^2$ and $w^2\in W\setminus\{0\}$; the same argument works with the eigenvalues interchanged. Both eigenspaces are consequently nonzero. Their intersection is zero, since a vector in both would satisfy $(\rho+\rho^2)w=w=0$. As $W$ has dimension two, each eigenspace has dimension one. There are exactly two eigenlines.

The number of eigenlines is thus $0$ for odd $m$ and $2$ for even $m$, namely $1+(-1)^m$. The remaining number is $(q+1)-(1+(-1)^m)=q-(-1)^m$.

\medskip
\noindent\textbf{Step 2: choose a generator satisfying $\theta^\sigma=\theta^2+\alpha\theta$.} Choose a line $\ell$ with independent conjugates and a nonzero vector $w\in\ell$. Then $w,w^\sigma$ are linearly independent over $\F_q$ and form a basis of $W$, so $w^2$ has a unique expansion in this basis. Its coefficient of $w^\sigma$ cannot be zero: otherwise $w^2=kw$ for some $k\in\F_q$, which would force $w=k\in\F_q$, contrary to \eqref{eq:ds-trace-zero-space}. We can therefore write the expansion uniquely as
\[
w^2=B(\alpha w+w^\sigma),\qquad B\in\F_q^*,\quad\alpha\in\F_q.
\]
Put $\theta=w/B$. Dividing the last equation by $B^2$ gives \eqref{eq:ds-generator-equation}. If the initial vector is replaced by $kw$ with $k\in\F_q^*$, its expansion becomes
\[
(kw)^2=(kB)\bigl(\alpha(kw)+(kw)^\sigma\bigr).
\]
Thus $B$ changes to $kB$, while $\alpha$ and $\theta=(kw)/(kB)$ remain unchanged. They depend only on the line. Conversely, suppose that another generator $k\theta$, with $k\in\F_q^*$, satisfies $(k\theta)^\sigma=(k\theta)^2+\alpha'(k\theta)$. Substitute $\theta^2=\theta^\sigma+\alpha\theta$ to obtain
\[
k\theta^\sigma=k^2\theta^\sigma+(k^2\alpha+k\alpha')\theta.
\]
The vectors $\theta,\theta^\sigma$ are independent, so their coefficients must agree: $k=k^2$ and $k^2\alpha+k\alpha'=0$. Since $k\ne0$, the first equality gives $k=1$, and the second then gives $\alpha'=\alpha$. This proves uniqueness.

Apply $\sigma$ to $\theta^2=\alpha\theta+\theta^\sigma$. Using \eqref{eq:ds-sigma-trace}, we get
\[
(\theta^\sigma)^2 =\alpha\theta^\sigma+\theta^{\sigma^2}=\theta+(\alpha+1)\theta^\sigma.
\]
Squaring $\theta^2=\alpha\theta+\theta^\sigma$ and substituting the preceding expression for $(\theta^\sigma)^2$ gives
\begin{align*}
\theta^4
&=\alpha^2\theta^2+(\theta^\sigma)^2\\
&=\alpha^2\theta^2+\theta+(\alpha+1)\theta^\sigma\\
&=\alpha^2\theta^2+\theta+(\alpha+1)(\theta^2+\alpha\theta)=c\theta^2+c\theta.
\end{align*}
Since $\theta\ne0$, division by $\theta$ yields
\begin{equation}\label{eq:ds-minimal-cubic}
\theta^3+c\theta+c=0.
\end{equation}
The element $\theta$ does not belong to $\F_q$ because it is a nonzero vector of $W$. By the tower law, $[\F_q(\theta):\F_q]$ divides $[\F_{q^3}:\F_q]=3$. This degree is not one, so it equals three. The monic cubic in \eqref{eq:ds-minimal-cubic} must be its minimal polynomial, so it is irreducible. In particular, $c\ne0$; alternatively, $c=0$ in \eqref{eq:ds-minimal-cubic} would give $\theta^3=0$.

\medskip
\noindent\textbf{Step 3: count the lines with $\alpha=0$.} For \(\alpha=0\), the two relations become \(\theta^3+\theta+1=0\) and \(\theta^{2^{jm}}=\theta^2\). By Lemma~\ref{lem:binary-cubic}, the roots of $X^3+X+1$ are three distinct elements of $\F_8$, and
\[
\theta^{2^{jm}}=\theta^2 \quad\Longleftrightarrow\quad jm\equiv1\pmod3.
\]
If $jm\not\equiv1\pmod3$, no line with $\alpha=0$ exists.

Suppose now that $jm\equiv1\pmod3$. Each of the three roots lies in $\F_{q^3}$, by Lemma~\ref{lem:binary-cubic}, and satisfies $\theta^\sigma=\theta^2$. Multiplying $\theta^3+\theta+1=0$ by $\theta$ gives $\theta^4+\theta^2+\theta=0$, and hence \(\Tr(\theta)=\theta+\theta^\sigma+\theta^{\sigma^2} =\theta+\theta^2+\theta^4=0.\) Moreover $3\nmid m$, so Lemma~\ref{lem:binary-cubic} also shows that none of these roots lies in $\F_q$. Thus $\theta,\theta^2$ are independent over $\F_q$: a relation $\theta^2=k\theta$ would force $\theta=k\in\F_q$. Each root consequently generates a line with independent conjugates and satisfies $\theta^\sigma=\theta^2$, which is \eqref{eq:ds-generator-equation} with $\alpha=0$. More explicitly, choose one root $\xi$ of $X^3+X+1$. The lines are
\[
\F_q\xi,\qquad \F_q\xi^2,\qquad \F_q\xi^4.
\]
Here a generator means a nonzero vector spanning the line over $\F_q$; the generators of the three displayed lines are $\xi,\xi^2,\xi^4$, respectively. Each of these three elements, when denoted by $\theta$, satisfies $\theta^\sigma=\theta^2$. If two of these lines coincided, that line would have two different generators satisfying \eqref{eq:ds-generator-equation}, contradicting the uniqueness proved in Step~2. Conversely, if a line with independent conjugates has $\alpha=0$, its unique generator $\theta$ from \eqref{eq:ds-generator-equation} satisfies $\theta^\sigma=\theta^2$. Since $c=\alpha^2+\alpha+1=1$, equation~\eqref{eq:ds-minimal-cubic} also gives $\theta^3+\theta+1=0$. Thus $\theta$ must be one of $\xi,\xi^2,\xi^4$, so there is no fourth line. The number is therefore three when $jm\equiv1\pmod3$ and zero otherwise, as expressed by $3I_j$.
\end{proof}

Lemma~\ref{lem:ds-lines} classifies the lines in $W$ and gives the number of lines of each type. To evaluate \eqref{eq:ds-weighted-count}, it remains to compute the contribution of a line with independent conjugates and the contribution of each eigenline. We state these two contributions below; their detailed proofs are given in Appendices~\ref{app:independent-conjugates} and~\ref{app:eigenlines}, respectively.

Here the \emph{contribution of a line} $\ell$ means its part of the double sum for $24\omega_6(f_j)$, namely
\[
\sum_{w\in\ell\setminus\{0\}}\sum_{t\in\F_q}(1+3\psi(t))\bigl(|E_{\beta(w,t)}|-2\bigr).
\]
For a generator $\theta$ of $\ell$, the substitution $w=B\theta$ is a bijection from $\F_q^*$ to $\ell\setminus\{0\}$. Thus the same expression is
\[
\sum_{B\in\F_q^*}\sum_{t\in\F_q}(1+3\psi(t))\bigl(|E_{\beta(B\theta,t)}|-2\bigr).
\]
The nonzero vectors of $W$ are partitioned by the lines, so adding these expressions over all lines gives exactly $24\omega_6(f_j)$. One divides this total by $24$ only at the end.

For a line with independent conjugates, Lemma~\ref{lem:ds-lines} provides its unique generator $\theta$ and the corresponding parameters $\alpha,c$. The next lemma gives the contribution of this line.

\begin{lemma}\label{lem:ds-ordinary-line}
Let $\theta,\alpha,c$ be as in Lemma~\ref{lem:ds-lines}, so that $\theta^\sigma=\theta^2+\alpha\theta$ and $c=\alpha^2+\alpha+1$. The contribution of the line $\F_q\theta$ to $24\omega_6(f_j)$ is
\begin{equation}\label{eq:ds-ordinary-line-sum}
\sum_{B\in\F_q^*}\sum_{t\in\F_q}(1+3\psi(t))\bigl(|E_{\beta(B\theta,t)}|-2\bigr)=
\begin{cases}
q(q-2),&\alpha=0,\\
q^2-2q+8,&\alpha\ne0.
\end{cases}
\end{equation}
\end{lemma}
\begin{proof}
The proof is given in Appendix~\ref{app:independent-conjugates}.
\end{proof}

Lemma~\ref{lem:ds-ordinary-line} gives the contribution of every line with independent conjugates. If $m$ is odd, these are all the lines in $W$. If $m$ is even, Lemma~\ref{lem:ds-lines} leaves two eigenlines to consider. The following lemma gives the contribution of each eigenline.

\begin{lemma}\label{lem:ds-eigenlines}
Suppose that $m$ is even, and let $\ell$ be either eigenline of $\sigma$ in $W$. The contribution of $\ell$ to $24\omega_6(f_j)$ is
\begin{equation}\label{eq:ds-eigenline-sum}
\sum_{w\in\ell\setminus\{0\}}\sum_{t\in\F_q}(1+3\psi(t))\bigl(|E_{\beta(w,t)}|-2\bigr)=(q-1)(q-8).
\end{equation}
\end{lemma}
\begin{proof}
The proof is given in Appendix~\ref{app:eigenlines}.
\end{proof}

The contributions of every type of line are now known from Lemmas~\ref{lem:ds-ordinary-line} and~\ref{lem:ds-eigenlines}. Combining them with the numbers of lines in Lemma~\ref{lem:ds-lines} evaluates the double sum
\[
\sum_{w\in W\setminus\{0\}}\sum_{t\in\F_q}
(1+3\psi(t))\bigl(|E_{\beta(w,t)}|-2\bigr),
\]
which equals $24\omega_6(f_j)$ by Lemma~\ref{lem:ds-weighted-count}. We therefore obtain the frequency $\omega_6(f_j)$, namely the number of elements $b\in\F_{q^3}$ for which $f_j(x+1)+f_j(x)=b$ has exactly six solutions.
\begin{lemma}\label{lem:six-total}
For $j=1,2$ one has
\begin{equation}\label{eq:main-six-frequency}
24\omega_6(f_j)=q^3-q^2-(1+7(-1)^m)q+8-24I_j .
\end{equation}
\end{lemma}
\begin{proof}
By \eqref{eq:ds-weighted-count}, $24\omega_6(f_j)$ is the sum of the contributions from all lines in $W$. Each nonzero vector belongs to exactly one line. Lemma~\ref{lem:ds-lines} gives the numbers of lines, and Lemmas~\ref{lem:ds-ordinary-line} and~\ref{lem:ds-eigenlines} give their contributions:
\begin{center}
\begin{tabular}{@{}lcc@{}}
\toprule
Type of line & Number of lines & Sum on each line\\
\midrule
Independent conjugates, $\alpha=0$      & $3I_j$ & $q(q-2)$\\
Independent conjugates, $\alpha\ne0$    & $q-(-1)^m-3I_j$ & $q^2-2q+8$\\
Eigenline & $1+(-1)^m$ & $(q-1)(q-8)$\\
\bottomrule
\end{tabular}
\end{center}
Multiplying the last two columns and adding gives
\begin{align*}
24\omega_6(f_j)
 &=3I_jq(q-2)+(q-(-1)^m-3I_j)(q^2-2q+8) +(1+(-1)^m)(q-1)(q-8)\\
 &= q^3-q^2-(1+7(-1)^m)q+8-24I_j .\qedhere
\end{align*}
\end{proof}

We are now ready to determine the complete differential spectra of $f_1(x)=x^{2q-1}$ and $f_2(x)=x^{2q^2-1}$ over $\F_{q^3}$.

\begin{theorem}\label{thm:unified-spectrum}
Let $q=2^m$ with $m\ge3$, and let $f_j(x)=x^{2q^j-1}$ on $\F_{q^3}$, where $j\in\{1,2\}$. Set $I_j=1$ if $jm\equiv1\pmod3$, and $I_j=0$ otherwise. The differential spectrum of $f_j$ is
\[
\mathbb{DS}_{f_j}=
\left\{\begin{aligned}
&\omega_0(f_j)=\frac{7q^3-q^2+\bigl(5-7(-1)^m\bigr)q-4-24I_j}{12},\\
&\omega_2(f_j)=\frac{3q^3+q^2+\bigl(7(-1)^m-3\bigr)q-8+24I_j}{8},\\
&\omega_6(f_j)=\frac{q^3-q^2-\bigl(1+7(-1)^m\bigr)q+8-24I_j}{24}, \qquad \omega_q(f_j)=1
\end{aligned}\right\}.
\]
\end{theorem}
\begin{proof}
By Lemma~\ref{lem:ds-reduction}, $b=1$ gives $q$ solutions and all other $b$ give $0,2$, or $6$ solutions. Since $q\ge8$, the four indices $0,2,6,q$ are distinct. In particular, $b=1$ is the unique element for which the equation has $q$ solutions, and hence $\omega_q(f_j)=1$. The two identities in \eqref{eq:ds-elementary-moments} and Lemma~\ref{lem:six-total} give
\begin{equation}\label{eq:main-moment-system}
\begin{aligned}
&24\omega_6(f_j) =q^3-q^2-(1+7(-1)^m)q+8-24I_j,\\
&\omega_0(f_j)+\omega_2(f_j)+\omega_6(f_j) =q^3-1,\\
&2\omega_2(f_j)+6\omega_6(f_j) =q^3-q.
\end{aligned}
\end{equation}
Solving \eqref{eq:main-moment-system} gives the asserted frequencies.
\end{proof}

The two spectra coincide exactly when $3\mid m$: then $I_1=I_2=0$, whereas otherwise their six-solution frequencies differ by one. Recall that CCZ equivalence means that an invertible $\F_2$-affine map of $\F_{q^3}\times\F_{q^3}$ takes one function's graph to the other's. The following remark shows that the equality of spectra here does not come from such an equivalence.

\begin{remark}
If $3\mid m$, the functions $x^{2q-1}$ and $x^{2q^2-1}$ on $\F_{q^3}$ have the same differential spectrum but are not CCZ equivalent.

Theorem~\ref{thm:unified-spectrum} gives the equality of the frequencies, since $I_1=I_2=0$. By Dempwolff's criterion for power functions \cite[Theorem~1.1]{Dempwolff2018}, equivalence would require one of the congruences
\[
2q^2-1\equiv 2^r(2q-1) \quad\text{or}\quad (2q-1)(2q^2-1)\equiv 2^r\pmod{q^3-1}, \qquad 0\le r<3m .
\]
Multiplication by $2$ modulo $2^{3m}-1$ cyclically shifts the $3m$ binary digits and therefore preserves the binary weight, namely the number of digits equal to $1$. The exponents $2^{m+1}-1$ and $2^{2m+1}-1$ have respectively $m+1$ and $2m+1$ ones, so the first congruence is impossible. For the second, use $q^3\equiv1$ to obtain the least nonnegative residue
\[
(2q-1)(2q^2-1)\equiv(q-2)(q^2-2)\pmod{q^3-1}.
\]
Since $m\ge3$, this residue is strictly between $4$ and $q^3-1$. Each factor is $2$ modulo $4$, so the product is divisible by $4$ but not by $8$. The only power of two with this property is $4$. As also $2^r<q^3-1$, the second congruence is impossible.
\end{remark}

Applying the symmetry in Lemma~\ref{lem:symmetry} to the spectra in Theorem~\ref{thm:unified-spectrum}, we can now determine the differential spectra of $g_1(x)=x^{q-1}$ and $g_2(x)=x^{q^2-1}$.
\begin{theorem}\label{cor:symmetric-partners}
Let $q=2^m$ with $m\ge4$, and let $g_j(x)=x^{q^j-1}$ on $\F_{q^3}$, where $j=1,2$. Let $I_j$ be as in Theorem~\ref{thm:unified-spectrum}. The differential spectrum of $g_j$ is
\[
\mathbb{DS}_{g_j}=
\left\{\begin{aligned}
&\omega_0(g_j)=\frac{7q^3-q^2+\bigl(5-7(-1)^m\bigr)q-16}{12}+I_j-2I_{3-j},\\
&\omega_2(g_j)=\frac{3q^3+q^2+\bigl(7(-1)^m-3\bigr)q}{8}-I_j+3I_{3-j},\\
&\omega_6(g_j)=\frac{q^3-q^2-\bigl(1+7(-1)^m\bigr)q+8}{24}-I_j-I_{3-j},\\
&\omega_8(g_j)=I_j,\qquad \omega_{q-2}(g_j)=1.
\end{aligned}\right\}.
\]
\end{theorem}
\begin{proof}
For $t=jm$, the symmetric parameter in Lemma~\ref{lem:symmetry} is $(3-j)m+1$. Thus $g_j$ and $f_{3-j}$ have the same frequencies over $b\notin\F_2$, and their exceptional counts satisfy
\begin{align}
\Delta_{g_j}(1,0)  &=\Delta_{f_{3-j}}(1,1)-2=q-2,\notag\\
\Delta_{g_j}(1,1)  &=\Delta_{f_{3-j}}(1,0)+2=2^{\gcd((3-j)m+1,\,3m)}=2+6I_j.
\label{eq:companions-exceptional}
\end{align}
Indeed, $(3-j)m+1$ is coprime to $m$, so its gcd with $3m$ divides $3$. Since $(3-j)m+1\equiv1-jm\pmod3$, that gcd is $3$ exactly when $I_j=1$.

Since $m\ge4$, we have $q-2>8$, so the values $0,2,6,8,q-2$ are distinct. The elements $b\notin\F_2$ give only $0,2,6$, while \eqref{eq:companions-exceptional} gives
\[
\omega_{q-2}(g_j)=1,\qquad \omega_8(g_j)=I_j.
\]
For $f_{3-j}$, the equation at $b=1$ has $q$ solutions and the equation at $b=0$ has $6I_j$ solutions. Indeed, the symmetry gives
\[
\Delta_{f_{3-j}}(1,0)
=\Delta_{g_j}(1,1)-2
=(2+6I_j)-2
=6I_j.
\]
Excluding $b=0,1$ therefore subtracts $I_j$ from its six-solution frequency. Neither $b=0$ nor $b=1$ gives six solutions for $g_j$ in the present range, so symmetry gives
\begin{equation}\label{eq:symmetric-six}
\omega_6(g_j)=\omega_6(f_{3-j})-I_j=\frac{q^3-q^2-(1+7(-1)^m)q+8}{24}-I_{3-j}-I_j.
\end{equation}
To find the remaining two frequencies, apply the identities in \eqref{eq:ds-elementary-moments}:
\[
\begin{aligned}
\omega_0(g_j)+\omega_2(g_j)+\omega_6(g_j)+I_j+1&=q^3,\\
2\omega_2(g_j)+6\omega_6(g_j)+8I_j+(q-2)&=q^3.
\end{aligned}
\]
Solving for them yields
\[
\begin{aligned}
\omega_2(g_j) &=\frac{q^3-q}{2}+1-4I_j-3\omega_6(g_j),\\
\omega_0(g_j) &=\frac{q^3+q}{2}-2+3I_j+2\omega_6(g_j).
\end{aligned}
\]
Substitution of \eqref{eq:symmetric-six} gives the displayed spectrum.
\end{proof}

\begin{remark}
The case $m=3$ follows from the same symmetry argument. Here $q=8$, $I_1=I_2=0$, and $q-2=6$. There are $21$ elements $b\notin\F_2$ giving six solutions, and $b=0$ contributes one more, so $\omega_6(g_j)=22$. The two identities in \eqref{eq:ds-elementary-moments} then give
\[
\mathbb{DS}_{g_j}
=\left\{
\omega_0(g_j)=300,\quad
\omega_2(g_j)=190,\quad
\omega_6(g_j)=22
\right\},
\qquad j=1,2.
\]
\end{remark}

\begin{remark}
The spectra of $g_1$ and $g_2$ coincide exactly when $3\mid m$. Indeed, if $m\ge4$ and $3\mid m$, then $I_1=I_2=0$, so every corresponding frequency in Theorem~\ref{cor:symmetric-partners} is the same for $j=1$ and $j=2$. If $m\ge4$ and $3\nmid m$, exactly one of $I_1,I_2$ is $1$, and hence the frequencies $\omega_8(g_1)=I_1$ and $\omega_8(g_2)=I_2$ are different. Together with the preceding remark for $m=3$, this proves the stated condition for all $m\ge3$. When $3\mid m$, these two functions are not CCZ equivalent either. Indeed, the binary weights of $q-1$ and $q^2-1$ are $m$ and $2m$, respectively, ruling out the first congruence in Dempwolff's criterion as in the remark following Theorem~\ref{thm:unified-spectrum}. The second congruence is also impossible. Since $q-1$ divides $q^3-1$, it would imply
\[
(q-1)(q^2-1)\equiv2^r\pmod{q-1}.
\]
The left-hand side is zero, whereas $2^r$ is coprime to the odd integer $q-1>1$.
\end{remark}

\section{Conclusion}\label{sec:conclusion}

In this paper, we determined the complete differential spectra of $x^{2q-1}$, $x^{2q^2-1}$, $x^{q-1}$, and $x^{q^2-1}$ over $\F_{q^3}$, where $q=2^m$ and $m\ge3$. For each function, we obtained all possible numbers of solutions of the differential equation and the frequency of each number. The first two functions have differential uniformity $q$, while the other two have differential uniformity $q-2$. For the first two functions, we used the relative trace to rewrite the differential equation and then evaluated the required counts using additive character sums. A known symmetry for the functions $x^{2^t-1}$ gave the spectra of the other two functions after accounting for the values $b=0,1$. We also showed that the two functions within each pair have the same differential spectrum exactly when $3\mid m$. In this case, however, they are not CCZ equivalent. These examples show that the differential spectrum alone does not determine the CCZ equivalence class of a power function.

A natural direction for further research is to determine the differential uniformities and, where possible, the complete differential spectra of the power functions $x^{2q^j-1}$ and $x^{q^j-1}$ over $\F_{q^k}$, where $1\le j<k$, for parameter ranges beyond those considered here. More generally, it would be interesting to investigate the differential properties of power functions of the form $x^{s(q^j-1)+1}$ over $\F_{q^k}$, where $s$ is a positive integer, and to understand how these properties depend on $s$, $j$, and the extension degree $k$.




\appendix
\refstepcounter{section}
\section*{Appendix \thesection: Proof of Lemma \ref{lem:ds-ordinary-line}}
\label{app:independent-conjugates}

This appendix proves Lemma~\ref{lem:ds-ordinary-line}. The proof has two parts. We first establish the change of coordinates in Lemma~\ref{lem:ds-line-coordinates}, including its range and inverse. We then use this change of coordinates to evaluate the character sums that give the contribution of a line with independent conjugates. Throughout this appendix, we use the notation of Section~\ref{sec:ds-main}.


For a fixed line with independent conjugates, its generator $\theta$ and the coefficients $\alpha,c$ are fixed. The variables still to be summed are $B\in\F_q^*$ and $t\in\F_q$. Lemma~\ref{lem:ds-line-coordinates} replaces these variables by the coordinates $u,z$ of $H_{\beta(B\theta,t)}(v)$. This is useful because Lemma~\ref{lem:elementary-fixed-points}, applied with $H=H_{\beta(B\theta,t)}$, gives $|E_{\beta(B\theta,t)}|-2=1+\psi(u/z^2)$ whenever $z\ne0$, as recorded in \eqref{eq:ds-extra-fixed-points}. To change the variables in a finite sum, we must know exactly which pairs $(u,z)$ occur and how to recover $t$ in the factor $1+3\psi(t)$. Lemma~\ref{lem:ds-line-coordinates} proves the required bijection and gives its inverse. Its range is the plane $\F_q^2$ with the affine line $\alpha u+(\alpha+1)z+1=0$ removed. Then, we use this range to evaluate the sum by character orthogonality and prove Lemma~\ref{lem:ds-ordinary-line}.

\begin{lemma}\label{lem:ds-line-coordinates}
Let $\theta,\alpha,c$ be as in Lemma~\ref{lem:ds-lines}. For $B\in\F_q^*$ and $t\in\F_q$, set $w=B\theta$, $v=w^\sigma$, and write $H_{\beta(w,t)}(v)=uw+zv$. The map $(B,t)\mapsto(u,z)$ is a bijection from $\F_q^*\times\F_q$ onto
\[
\{(u,z)\in\F_q^2:\alpha u+(\alpha+1)z+1\ne0\}.
\]
Its inverse is
\begin{equation}\label{eq:ds-coordinate-inverse}
B=\frac{\alpha u+(\alpha+1)z+1}{c},\quad
t=\frac{\bigl(\alpha u+(\alpha+1)z+1\bigr)\bigl((\alpha+1)u+\alpha z+\alpha\bigr)}{c}.
\end{equation}
\end{lemma}

\begin{proof}
The purpose of the calculation is to determine $u,z$ in $H_{\beta(w,t)}(v)=uw+zv$ and then recover $B,t$ from them. By the definition of $H_\beta$, the expression to compute is
\[
H_{\beta(w,t)}(v)=\beta(w,t)v^2+\bigl(\beta(w,t)v^2\bigr)^\sigma+v^2.
\]
We therefore first express $v^2$ in the basis $w,v$, then compute $\beta(w,t)v^2$, and finally add its $\sigma$-conjugate and $v^2$. For the middle computation it is convenient to use the basis $1,\theta,\theta^2$ of $\F_{q^3}$ over $\F_q$: the relation $\theta^3=c\theta+c$ reduces higher powers, and the constant coefficient cancels when the conjugate is added. After obtaining $u,z$, Step~2 inverts their two equations to recover $B,t$.

\noindent\textbf{Step 1: compute the two coordinates.} We start with the expression whose $w$- and $v$-coordinates are needed. Since $v=w^\sigma$, the definition of $\beta(w,t)$ gives
\[
H_{\beta(w,t)}(v)=\beta(w,t)v^2+\bigl(\beta(w,t)v^2\bigr)^\sigma+v^2=\frac{v^2+v+t}{w^2}\,v^2+\left(\frac{v^2+v+t}{w^2}\,v^2\right)^\sigma+v^2.
\]
The first two summands are a product and its $\sigma$-conjugate. We first expand the product in the basis $1,\theta,\theta^2$ of $\F_{q^3}$ over $\F_q$. After adding its $\sigma$-conjugate, the constant term cancels. The resulting sum, as well as $v^2$, belongs to $W$ and can then be expressed in the basis $w,v$.

The relation $\theta^2=\alpha\theta+\theta^\sigma$ and its $\sigma$-conjugate give
\begin{equation}\label{eq:ds-ordinary-products}
w^2=B(\alpha w+v),\qquad v^2=Bw+B(\alpha+1)v.
\end{equation}
For the first equality, multiply $\theta^2=\alpha\theta+\theta^\sigma$ by $B^2$ and use $w=B\theta$ and $v=B\theta^\sigma$. For the second equality, apply $\sigma$ to the first. Because $B,\alpha\in\F_q$ are fixed by $\sigma$ and $v^\sigma=w^{\sigma^2}=w+v$, this gives
\[
v^2=B(\alpha v+v^\sigma)=B(\alpha v+w+v)=Bw+B(\alpha+1)v.
\]
We also have
\[
\frac vw=\theta+\alpha,\qquad v=B(\theta^2+\alpha\theta), \qquad \beta(w,t)=\frac{v^2+v+t}{w^2}.
\]
Indeed, $v/w=\theta^\sigma/\theta=\theta+\alpha$, obtained by dividing \eqref{eq:ds-generator-equation} by $\theta\ne0$. Consequently, the first product in the displayed expression for $H_{\beta(w,t)}(v)$ can be expanded as follows:
\[
\beta(w,t)v^2=(v^2+v+t)(\theta+\alpha)^2
=\bigl(v(\theta+\alpha)\bigr)^2+v(\theta+\alpha)^2+t(\theta+\alpha)^2.
\]
We compute these three summands separately. The first can be obtained by squaring $v(\theta+\alpha)$, the second by multiplying that expression once more by $\theta+\alpha$, and the third by expanding $t(\theta+\alpha)^2$.

Because $v=B\theta(\theta+\alpha)$, we begin with the product
\[
v(\theta+\alpha)=B\theta(\theta+\alpha)^2=B(\theta^3+\alpha^2\theta)=B\bigl((c+\alpha^2)\theta+c\bigr)=B\bigl((\alpha+1)\theta+c\bigr).
\]
The second equality uses $(\theta+\alpha)^2=\theta^2+\alpha^2$; the third uses $\theta^3=c\theta+c$. Multiply once more by $\theta+\alpha$ and collect the powers of $\theta$:
\[
v(\theta+\alpha)^2=B\bigl((\alpha+1)\theta+c\bigr)(\theta+\alpha)=B\bigl((\alpha+1)\theta^2+\theta+\alpha c\bigr).
\]
Here $\alpha(\alpha+1)+c=1$ because $c=\alpha^2+\alpha+1$. For the remaining two terms we have
\[
\bigl(v(\theta+\alpha)\bigr)^2=B^2(\alpha+1)^2\theta^2+B^2c^2,\qquad t(\theta+\alpha)^2=t\theta^2+t\alpha^2.
\]
Adding these and the preceding product gives
\begin{align}
\beta(w,t)v^2
&=(v^2+v+t)(\theta+\alpha)^2\notag\\
&=\bigl(v(\theta+\alpha)\bigr)^2
    +v(\theta+\alpha)^2+t(\theta+\alpha)^2\notag\\
&=B^2c^2+B\alpha c+t\alpha^2+B\theta\notag+\bigl(t+B^2(\alpha+1)^2+B(\alpha+1)\bigr)\theta^2.
\label{eq:ds-expanded-a-v-square}
\end{align}
We have now computed the first of the three summands in $H_{\beta(w,t)}(v)$. Every coefficient in this expression belongs to $\F_q$ and is therefore fixed by $\sigma$. When we add its $\sigma$-conjugate, the constant term $B^2c^2+B\alpha c+t\alpha^2$ cancels, because it occurs twice in characteristic two. The remaining terms give
\[
\beta(w,t)v^2+\bigl(\beta(w,t)v^2\bigr)^\sigma=B(\theta+\theta^\sigma)+\bigl(t+B^2(\alpha+1)^2+B(\alpha+1)\bigr)\bigl(\theta^2+(\theta^\sigma)^2\bigr).
\]
To express this sum in the basis $w,v$, we use the identities
\[
\theta+\theta^\sigma=\frac{w+v}{B},\qquad
\theta^2+(\theta^\sigma)^2=\frac{(\alpha+1)w+\alpha v}{B}.
\]
For example, the second identity follows by adding $\theta^2=\alpha\theta+\theta^\sigma$ and $(\theta^\sigma)^2=\theta+(\alpha+1)\theta^\sigma$. Substituting these two identities into the last sum and then adding $v^2$ from \eqref{eq:ds-ordinary-products} gives the full expression we set out to compute:
\begin{align*}
H_{\beta(w,t)}(v)=w+v+\frac{t+B^2(\alpha+1)^2+B(\alpha+1)}{B}\bigl((\alpha+1)w+\alpha v\bigr)+Bw+B(\alpha+1)v.
\end{align*}
Since $w,v$ are a basis, the coefficient of $w$ in this expression is $u$ and the coefficient of $v$ is $z$. Collecting and then simplifying each coefficient separately yields
\begin{align*}
&u=1+B+\frac{\alpha+1}{B}\bigl(t+B^2(\alpha+1)^2+B(\alpha+1)\bigr)=\frac{\alpha+1}{B}t+\alpha Bc+\alpha^2,\\
&z=1+B(\alpha+1)+\frac{\alpha}{B}\bigl(t+B^2(\alpha+1)^2+B(\alpha+1)\bigr)=\frac{\alpha}{B}t+B(\alpha^3+1)+c.
\end{align*}
Here $1+(\alpha+1)^2=\alpha^2$, $1+\alpha(\alpha+1)=c$, and the coefficients of $B$ simplify using $1+(\alpha+1)^3=\alpha c$ and $(\alpha+1)+\alpha(\alpha+1)^2=\alpha^3+1$.
Thus
\begin{equation}\label{eq:ds-coordinate-coefficients}
u=\frac{\alpha+1}{B}t+\alpha Bc+\alpha^2,
\qquad
z=\frac{\alpha}{B}t+B(\alpha^3+1)+c.
\end{equation}

\medskip
\noindent\textbf{Step 2: prove bijectivity and obtain the inverse.} Set $r=t/B$. For $B\ne0$, the correspondence $(B,t)\leftrightarrow(B,r)$ is a bijection. Since $\alpha^3+1=(\alpha+1)c$, equations \eqref{eq:ds-coordinate-coefficients} become
\begin{equation}\label{eq:ds-affine-coordinate-map}
\begin{pmatrix}u+\alpha^2\\z+c\end{pmatrix} = \begin{pmatrix}\alpha+1&\alpha c\\ \alpha&(\alpha+1)c\end{pmatrix}
\begin{pmatrix}r\\B\end{pmatrix}.
\end{equation}
The determinant is $c((\alpha+1)^2+\alpha^2)=c$, which is nonzero. Hence this formula extends to an affine bijection of the whole plane $\F_q^2$, including pairs with $B=0$.

To obtain the inverse explicitly, we solve the two equations in \eqref{eq:ds-affine-coordinate-map}. Multiply the first equation by $\alpha$ and the second by $\alpha+1$, then add. The $r$-terms cancel and the result is
\[
\alpha u+(\alpha+1)z+\alpha^3+(\alpha+1)c=cB.
\]
Because $\alpha^3+(\alpha+1)c=1$, this gives the formula for $B$ in \eqref{eq:ds-coordinate-inverse}. Next, multiply the first equation by $\alpha+1$ and the second by $\alpha$, and add. The $B$-terms cancel, and
\[
r=(\alpha+1)u+\alpha z+(\alpha+1)\alpha^2+\alpha c=(\alpha+1)u+\alpha z+\alpha.
\]
Finally $t=Br$ gives the stated formula for $t$. The original restriction $B\ne0$ is exactly $\alpha u+(\alpha+1)z+1\ne0$, which proves the claimed range and bijectivity.
\end{proof}


We can now evaluate the contribution of a line with independent conjugates to \eqref{eq:ds-weighted-count}. Lemma~\ref{lem:ds-line-coordinates} specifies the pairs $(u,z)$ that occur and expresses $t$ in terms of them. Lemma~\ref{lem:elementary-fixed-points} gives the number of vectors $y\in W\setminus\{0,w\}$ satisfying $H_{\beta(w,t)}(y)=y$; this number is $|E_{\beta(w,t)}|-2$. To prove Lemma~\ref{lem:ds-ordinary-line}, we combine these two formulas and evaluate the resulting character sums.

\begin{proof}[Proof of Lemma~\ref{lem:ds-ordinary-line}]
We use the coordinate change of Lemma~\ref{lem:ds-line-coordinates} to express the summand in terms of $u,z$. The resulting domain omits one affine line. We first evaluate the sum over all $u\in\F_q$ and $z\in\F_q^*$, and then subtract the omitted pairs. For the full sum, the key is to rewrite $\psi(t)$ with an argument that is linear in $u$ when $z$ is fixed; character orthogonality will then evaluate the sum over $u$.

\noindent\textbf{Step 1: express the sum in the new coordinates.} For each $B\ne0$ put $w=B\theta$. Change variables from $(B,t)$ to $(u,z)$ by Lemma~\ref{lem:ds-line-coordinates}. The terms with $z=0$ contribute zero by Lemma~\ref{lem:elementary-fixed-points}. For $z\ne0$, $|E_{\beta(w,t)}|-2=1+\psi(u/z^2)$, so
\begin{equation}\label{eq:ds-line-character-sum}
\sum_{B\in\F_q^*}\sum_{t\in\F_q}(1+3\psi(t))\bigl(|E_{\beta(B\theta,t)}|-2\bigr)=\sum_{\substack{u\in\F_q,\ z\in\F_q^*\\ \alpha u+(\alpha+1)z+1\ne0}}(1+3\psi(t))(1+\psi(u/z^2)),
\end{equation}
where, for each pair $(u,z)$ in the sum,
\[
t=\frac{\bigl(\alpha u+(\alpha+1)z+1\bigr)\bigl((\alpha+1)u+\alpha z+\alpha\bigr)}{c}.
\]
To use character orthogonality, it is convenient to let $u$ range over all of $\F_q$ for each $z\ne0$. We will subtract exactly the pairs $\alpha u+(\alpha+1)z+1=0$ that have thereby been added. The displayed polynomial expression for $t$ is defined there as well and gives $t=0$; these added pairs are used only to evaluate the sum, not as parameters for a basis with $B=0$.

\medskip
\noindent\textbf{Step 2: simplify the trace of $t$.} We now rewrite the character of the expression for $t$ displayed just above. The aim is to make its dependence on $u$ linear and to show explicitly which value of $z$ makes that coefficient zero. Since $c\ne0$ and squaring is a bijection on $\F_q$, the element $\sqrt c$ exists and is nonzero. The entire calculation is
\begin{align}
\psi(t)
&=\psi\left(\frac{\bigl(\alpha u+(\alpha+1)z+1\bigr)\bigl((\alpha+1)u+\alpha z+\alpha\bigr)}{c}\right)\notag\\
&=\psi\left(\frac{c+1}{c}(u^2+z^2)+\frac{uz}{c}+u+\frac{\alpha^2}{c}z+\frac{\alpha}{c}\right)\notag\\
&=\psi\left(\frac{uz}{c}+\left(1+\frac1{\sqrt c}\right)(u+z)+u+\frac{\alpha^2}{c}z+\frac{\alpha}{c}\right)\notag\\
&=\psi\left(\frac{uz}{c}+\frac{u}{\sqrt c}+\left(\frac{\alpha+1}{c}+\frac1{\sqrt c}\right)z+\frac{\alpha}{c}\right)\notag\\
&=\psi\left(\frac{uz}{c}+\frac{u}{\sqrt c}+\left(\frac{\alpha+1}{c}+\frac1{\sqrt c}\right)z+\frac{\alpha+1}{\sqrt c}+1\right)\notag\\
&=\psi\left(\frac{(u+\alpha+1+\sqrt c)(z+\sqrt c)}{c}\right).
\label{eq:ds-character-factorization}
\end{align}
We explain each equality. The first recalls the displayed formula for $t$. The second expands its numerator: the coefficients of $u^2,z^2$ are both $\alpha(\alpha+1)=c+1$, the coefficient of $uz$ is $\alpha^2+(\alpha+1)^2=1$, the linear coefficients of $u,z$ are $c,\alpha^2$, and the constant term is $\alpha$.

The third equality uses $\psi(\gamma r^2)=\psi(\sqrt\gamma\,r)$ separately for the $u^2$- and $z^2$-terms. Here
\[
\sqrt{\frac{c+1}{c}}=1+\frac1{\sqrt c},
\]
as is seen by squaring both sides. Using $\psi(a+b)=\psi(a)\psi(b)$, we may apply $\psi(\gamma r^2)=\psi(\sqrt{\gamma}\,r)$ separately to the two quadratic terms, while keeping the other terms unchanged. The fourth equality collects the linear terms, using
\[
\left(1+\frac1{\sqrt c}\right)+1=\frac1{\sqrt c},
\qquad
1+\frac1{\sqrt c}+\frac{\alpha^2}{c}=\frac{\alpha+1}{c}+\frac1{\sqrt c}.
\]

For the fifth equality, the two arguments differ only by the constant
\[
\frac{\alpha}{c}+\frac{\alpha+1}{\sqrt c}+1=\left(\frac{\alpha+1}{\sqrt c}\right)^2+\frac{\alpha+1}{\sqrt c}.
\]
Indeed, $\alpha+c=\alpha^2+1=(\alpha+1)^2$. Every element of the form $r^2+r$ has absolute trace zero, since $\tr(r^2)=\tr(r)$. Adding this constant therefore leaves the character value unchanged. The sixth equality factors the preceding argument; expanding its product gives exactly the preceding line. Thus the third and fifth equalities use equality of absolute traces, while the other equalities are algebraic identities.

\medskip
\noindent\textbf{Step 3: evaluate the complete sum.} Expanding the product, the complete sum is
\begin{equation}\label{eq:ds-complete-rectangle}
\sum_{\substack{u\in\F_q, z\in\F_q^*}} \bigl[1+\psi(u/z^2)+3\psi(t)+3\psi(t+u/z^2)\bigr].
\end{equation}
The constant term contributes $q(q-1)$. For each fixed $z\ne0$, the coefficient $1/z^2$ is nonzero, so orthogonality gives $\sum_{u\in\F_q}\psi(u/z^2)=0$.

In \eqref{eq:ds-character-factorization}, the coefficient of $u$ is $(z+\sqrt c)/c$. Unless $z=\sqrt c$, the sum over $u$ is zero. At $z=\sqrt c$, the entire character argument is zero, so every one of its $q$ terms equals $1$. Since $\sqrt c\ne0$ is included among the allowed values of $z$, we obtain
\begin{equation}\label{eq:ds-first-rectangle-character}
\sum_{\substack{u\in\F_q,z\in\F_q^*}}\psi(t)=q.
\end{equation}

For the mixed term, add $u/z^2$ to the factored character argument. Its coefficient of $u$ is
\[
\frac{z+\sqrt c}{c}+\frac1{z^2}.
\]
The polynomial $X^3+cX+c$ is irreducible by Lemma~\ref{lem:ds-lines}. Thus Lemma~\ref{lem:cubic-coefficient} shows that this coefficient is nonzero for every $z\in\F_q^*$. For each fixed $z$, the other term in the character argument is constant in $u$. Using $\psi(a+b)=\psi(a)\psi(b)$, we factor out the character value of the term that is constant in $u$. The remaining sum is zero by character orthogonality, because the coefficient of $u$ is nonzero. Therefore
\[
\sum_{\substack{u\in\F_q,z\in\F_q^*}}\psi(t+u/z^2)=0.
\]
The value of \eqref{eq:ds-complete-rectangle} is consequently
\begin{equation}\label{eq:ds-complete-sum-value}
q(q-1)+0+3q+0=q^2+2q.
\end{equation}

\medskip
\noindent\textbf{Step 4: subtract the excluded line.} The pairs to remove satisfy $\alpha u+(\alpha+1)z+1=0$ with $z\ne0$. On this line, \eqref{eq:ds-coordinate-inverse} gives $t=0$, so $1+3\psi(t)=4$. If $\alpha=0$, its equation is $z=1$, with $u$ arbitrary. Its contribution is
\[
4\sum_{u\in\F_q}(1+\psi(u))=4q.
\]
Subtracting this from \eqref{eq:ds-complete-sum-value} gives $q^2+2q-4q=q(q-2)$.

If $\alpha\ne0$, each $z\in\F_q^*$ gives exactly one excluded pair, with $u=((\alpha+1)z+1)/\alpha$. On this pair,
\begin{align*}
\psi(u/z^2)=\psi\left(\frac{\alpha+1}{\alpha z}+\frac1{\alpha z^2}\right)=\psi\left(\frac{(\alpha+1)^2}{\alpha^2z^2}+\frac1{\alpha z^2}\right)=\psi\left(\frac{c}{\alpha^2z^2}\right).
\end{align*}
Here we used \eqref{eq:ds-character-properties} and $(\alpha+1)^2+\alpha=\alpha^2+\alpha+1=c$. As $z$ runs through $\F_q^*$, so does $c/(\alpha^2z^2)$: squaring and inversion each permute $\F_q^*$, as does multiplication by the fixed nonzero scalar $c/\alpha^2$. Thus the character sum here is $\sum_{y\in\F_q^*}\psi(y)=-1$, whereas the sum of the constant $1$ is $q-1$.

The excluded contribution is therefore
\[
4\sum_{z\in\F_q^*}\left(1+\psi\left(\frac{c}{\alpha^2z^2}\right)\right) =4\bigl((q-1)-1\bigr)=4(q-2).
\]
Subtracting from \eqref{eq:ds-complete-sum-value} now gives $q^2+2q-4(q-2)=q^2-2q+8$, completing the proof.
\end{proof}

\refstepcounter{section}
\section*{Appendix \thesection: Proof of Lemma \ref{lem:ds-eigenlines}}\label{app:eigenlines}

This appendix proves Lemma~\ref{lem:ds-eigenlines}. We retain the notation of Section~\ref{sec:ds-main} and treat one eigenline at a time.

\begin{proof}[Proof of Lemma~\ref{lem:ds-eigenlines}]
We use the same strategy as in Lemma~\ref{lem:ds-ordinary-line}: choose a basis, compute the coordinates $u,z$, and change variables so that character orthogonality can be applied. On an eigenline, $w^\sigma$ is a scalar multiple of $w$, so we will use $w=B\eta$ and $v=B\eta^2$ as the basis. We first show that $\eta^3$ is a noncube in $\F_q^*$; this will ensure that the coefficient of the mixed character in Step~3 never vanishes. The generator $\eta$ is fixed throughout the proof, while $B\in\F_q^*$ and $t\in\F_q$ range over all their possible values.

\noindent\textbf{Step 1: choose a basis and identify a noncube.} Choose $\eta\in\ell\setminus\{0\}$ and write $\eta^\sigma=\rho\eta$, where $\rho^2+\rho+1=0$. By Lemma~\ref{lem:ds-lines}, $\rho$ belongs to $\F_q$ and is different from $0,1$. We have $\rho^3=1$ and $1+\rho^2=\rho$. In particular,
\[
(\eta^3)^\sigma=(\eta^\sigma)^3=(\rho\eta)^3=\rho^3\eta^3=\eta^3.
\]
The fixed field of $\sigma$ is $\F_q$, so this equality implies $\eta^3\in\F_q$. Since $\eta\ne0$, in fact $\eta^3\in\F_q^*$.

This element is not a cube in $\F_q^*$. Indeed, suppose that $\eta^3=k^3$ for some $k\in\F_q^*$. Dividing by $k^3$ gives $(\eta/k)^3=1$. Because $m$ is even, all three cube roots of unity belong to $\F_q$; more explicitly,
\[
X^3-1=(X-1)(X-\rho)(X-\rho^2),
\]
where $1,\rho,\rho^2$ are distinct. Hence $\eta/k\in\{1,\rho,\rho^2\}\subseteq\F_q$, and multiplication by $k$ would give $\eta\in\F_q$. This is impossible because $\eta$ is a nonzero vector of $W$ and $W\cap\F_q=\{0\}$. This proves the noncube assertion.

Every nonzero vector of $\ell$ has the unique form $w=B\eta$ with $B\in\F_q^*$. For each such $B$, put $v=B\eta^2$. The space $W$ is stable under squaring and multiplication by elements of $\F_q$, so both $w$ and $v$ belong to $W$. They are linearly independent over $\F_q$: otherwise, as $w\ne0$, we could write $v=kw$ with $k\in\F_q$, and
\[
B\eta^2=kB\eta\quad\Longrightarrow\quad\eta=k\in\F_q,
\]
again a contradiction. Since $W$ has dimension two over $\F_q$, the vectors $w,v$ form a basis. Notice that in this proof $v=B\eta^2$, rather than $w^\sigma$; the latter is a scalar multiple of $w$ on an eigenline.

We now record the identities needed for the coordinate calculation. Since $B^\sigma=B$,
\[
w^\sigma=\rho w,\qquad v^\sigma=B(\eta^\sigma)^2=B\rho^2\eta^2=\rho^2v,
\]
and
\[
v^2=B^2\eta^4=B\eta^3(B\eta)=B\eta^3w.
\]
Substituting $w^\sigma=\rho w$ into \eqref{eq:ds-a-t-definition} also gives
\[
\beta(w,t)=\frac{\rho^2w^2+\rho w+t}{w^2}=\rho^2+\frac\rho w+\frac{t}{w^2}.
\]
Every denominator here is nonzero because $w=B\eta\ne0$.

\medskip
\noindent\textbf{Step 2: compute the coordinates and change variables.} To apply Lemma~\ref{lem:elementary-fixed-points}, we need the coefficients $u,z$ in $H_{\beta(w,t)}(v)=uw+zv$. Start with the definition and substitute the expression for $\beta(w,t)$ obtained in Step~1:
\[
H_{\beta(w,t)}(v)=\beta(w,t)v^2+\bigl(\beta(w,t)v^2\bigr)^\sigma+v^2=\left(\rho^2+\frac\rho w+\frac{t}{w^2}\right)v^2+\left[\left(\rho^2+\frac\rho w+\frac{t}{w^2}\right)v^2\right]^\sigma+v^2.
\]
We will first expand the product in the first summand. Its conjugate then gives the second summand, and the final summand is already known from Step~1 to be $B\eta^3w$. After collecting the coefficients of $w,v$, we will show that these coefficients can replace $B,t$ as the summation variables.

Put $r=t/B$. For a fixed $B\ne0$, multiplication by $1/B$ permutes $\F_q$, so $t$ ranges over $\F_q$ exactly when $r$ does. Multiply the three terms of $\beta(w,t)$ separately by $v^2$. Since $w=B\eta$ and $v=B\eta^2$, one has $v/w=\eta$. Consequently,
\[
v^2=B\eta^3w,\qquad\frac{v^2}{w}=B\eta^3,\qquad \frac{v^2}{w^2}=\left(\frac vw\right)^2=\eta^2=\frac vB.
\]
The term from $\rho^2$ is $B\eta^3\rho^2w$; the term from $\rho/w$ is the scalar $B\eta^3\rho$; and the term from $t/w^2$ is $t(v/B)=(t/B)v=rv$. In particular, the coefficient of $v$ is $r$, not $t$. Therefore
\[
\beta(w,t)v^2=B\eta^3\rho^2w+rv+B\eta^3\rho.
\]

All four elements $B,\eta^3,\rho,r$ belong to $\F_q$ and are fixed by $\sigma$. Taking the $\sigma$-conjugate therefore gives
\[
\bigl(\beta(w,t)v^2\bigr)^\sigma=B\eta^3\rho^2w^\sigma+rv^\sigma+B\eta^3\rho=B\eta^3w+\rho^2rv+B\eta^3\rho.
\]
We next add this expression, the preceding expression for $\beta(w,t)v^2$, and $v^2=B\eta^3w$, as required by the definition of $H_\beta$. Collecting the coefficients gives
\[
H_{\beta(w,t)}(v)
=\bigl(B\eta^3\rho^2w+rv+B\eta^3\rho\bigr)+\bigl(B\eta^3w+\rho^2rv+B\eta^3\rho\bigr)+B\eta^3w
=B\eta^3\rho^2w+\rho rv.
\]
The two constant terms cancel, as do the two terms $B\eta^3w$; the last equality also uses $1+\rho^2=\rho$. Thus the coordinates in Lemma~\ref{lem:elementary-fixed-points} are
\[
u=B\eta^3\rho^2,\qquad z=\rho r.
\]

The factors $\eta^3\rho^2$ and $\rho$ are fixed nonzero elements of $\F_q$. Hence $B\mapsto u$ is a bijection of $\F_q^*$, and $r\mapsto z$ is a bijection of $\F_q$. Together with $r=t/B$, this proves that the change of variables $(B,t)\mapsto(u,z)$ is a bijection from $\F_q^*\times\F_q$ onto $\F_q^*\times\F_q$. Its inverse is explicitly
\[
B=\frac{u}{\eta^3\rho^2},\qquad r=\frac z\rho,\qquad t=Br=\frac{uz}{\eta^3\rho^3}=\frac{uz}{\eta^3}.
\]
These formulas also apply when $z=0$, in which case $r=t=0$.

For every pair $(B,t)$, the definition of $\beta(B\eta,t)$ ensures that $H_{\beta(B\eta,t)}(w)=w$. We may therefore apply \eqref{eq:elementary-other-fixed}. When $z=0$ there are no fixed vectors other than $0,w$, and thus the factor $|E_{\beta(B\eta,t)}|-2$ is zero. When $z\ne0$, that factor is $1+\psi(u/z^2)$. The factor $1+3\psi(t)$ becomes $1+3\psi(uz/\eta^3)$. Because the change of variables is bijective, every pair is counted once, with no multiplicity factor. Consequently,
\begin{equation}\label{eq:ds-eigen-rectangle}
\sum_{B\in\F_q^*}\sum_{t\in\F_q}(1+3\psi(t))\bigl(|E_{\beta(B\eta,t)}|-2\bigr)
=\sum_{u,z\in\F_q^*}\left(1+3\psi\left(\frac{uz}{\eta^3}\right)\right)\left(1+\psi\left(\frac u{z^2}\right)\right).
\end{equation}

\medskip
\noindent\textbf{Step 3: apply orthogonality.} Fix $z\in\F_q^*$. Expand the product in
\eqref{eq:ds-eigen-rectangle} and use $\psi(a)\psi(b)=\psi(a+b)$. Its inner sum over $u$ is
\[
\sum_{u\in\F_q^*}\left[1+\psi\left(\frac{u}{z^2}\right) +3\psi\left(\frac{uz}{\eta^3}\right) +3\psi\left(u\left(\frac z{\eta^3}+\frac1{z^2}\right)\right)\right].
\]
Each character argument is a scalar multiple of $u$. The first two coefficients, $1/z^2$ and $z/\eta^3$, are nonzero because both $z$ and $\eta^3$ are nonzero. For the third,
\[
\frac z{\eta^3}+\frac1{z^2}=\frac{z^3+\eta^3}{\eta^3z^2}.
\]
If this coefficient were zero, its numerator would vanish, giving $z^3=\eta^3$. Since $z\in\F_q^*$, that equality would express $\eta^3$ as a cube in $\F_q^*$, contradicting Step~1. Thus all three coefficients are nonzero.

By \eqref{eq:ds-orthogonality}, the sum over $u\in\F_q^*$ of each of these three characters is $-1$. The constant term contributes $q-1$, so the full inner sum is
\[
(q-1)+(-1)+3(-1)+3(-1)=q-8.
\]
This value is independent of $z$. There are exactly $q-1$ choices of $z\in\F_q^*$, and their sum is therefore $(q-1)(q-8)$. Since $w=B\eta$ runs through all nonzero vectors of the fixed line $\ell$, this is precisely the quantity in \eqref{eq:ds-eigenline-sum}.
\end{proof}


\begin{thebibliography}{99}
\bibitem{BCC2010Spectrum} C.~Blondeau, A.~Canteaut, and P.~Charpin, Differential properties of power functions, \emph{International Journal of Information and Coding Theory} \textbf{1}(2) (2010), 149--170.
\bibitem{BCC2010ISIT} C.~Blondeau, A.~Canteaut, and P.~Charpin, Differential properties of power functions, in \emph{2010 IEEE International Symposium on Information Theory}, Austin, Texas, 2010, 2478--2482.
\bibitem{BlondeauCanteautCharpin2011} C.~Blondeau, A.~Canteaut, and P.~Charpin, Differential properties of $x\mapsto x^{2^t-1}$, \emph{IEEE Transactions on Information Theory} \textbf{57}(12) (2011), 8127--8137.
\bibitem{BP2014Six} C.~Blondeau and L.~Perrin, More differentially 6-uniform power functions, \emph{Designs, Codes and Cryptography} \textbf{73}(2) (2014), 487--505.
\bibitem{BihamShamir1991} E.~Biham and A.~Shamir, Differential cryptanalysis of DES-like cryptosystems, \emph{Journal of Cryptology} \textbf{4}(1) (1991), 3--72.
\bibitem{Dempwolff2018} U.~Dempwolff, CCZ equivalence of power functions, \emph{Designs, Codes and Cryptography} \textbf{86} (2018), 665--692.
\bibitem{LidlNiederreiter1997} R.~Lidl and H.~Niederreiter, \emph{Finite Fields}, second edition, Encyclopedia of Mathematics and its Applications, vol.~20, Cambridge University Press, Cambridge, 1997.
\bibitem{Li.shu} S. Li, T. Feng, and G. Ge, On the weight distribution of cyclic codes with Niho exponents, IEEE Trans. Inf. Theory, 60 (2014) 3903-3912.
\bibitem{Nyberg1994} K.~Nyberg, Differentially uniform mappings for cryptography, in \emph{Advances in Cryptology EUROCRYPT '93}, T.~Helleseth (ed.), Lecture Notes in Computer Science, vol.~765, Springer, Berlin, 1994, 55--64.
\bibitem{TuEtAl2023} Z.~Tu, N.~Li, Y.~Wu, X.~Zeng, X.~Tang, and Y.~Jiang, On the differential spectrum and the AP$c$N property of a class of power functions over finite fields, \emph{IEEE Transactions on Information Theory} \textbf{69}(1) (2023), 582--597.
\bibitem{XiongYan2017} M.~Xiong and H.~Yan, A note on the differential spectrum of a differentially $4$-uniform power function, \emph{Finite Fields and Their Applications} \textbf{48} (2017), 117--125.
\bibitem{XiongYanYuan2018} M.~Xiong, H.~Yan, and P.~Yuan, On a conjecture of differentially $8$-uniform power functions, \emph{Designs, Codes and Cryptography} \textbf{86}(8) (2018), 1601--1621.
\bibitem{xiong} M. Xiong and H. Yan, On correlation distribution of Niho-type decimation $d=3(p^m-1)+1$, IEEE Trans. Inf. Theory, 70 (2024) 8289-8302.
\bibitem{XieEtAl2023} X.~Xie, S.~Mesnager, N.~Li, D.~He, and X.~Zeng, On the Niho type locally-APN power functions and their boomerang spectrum, \emph{IEEE Transactions on Information Theory} \textbf{69}(6) (2023), 4056--4064.
\bibitem{xia1} Y. Xia, N. Li, X. Zeng, and T. Helleseth, An open problem on the distribution of a Niho-type cross-correlation function, IEEE Trans. Inf. Theory, 62 (2016) 7546-7554.
\bibitem{xia2} Y. Xia, N. Li, X. Zeng, and T. Helleseth, On the correlation distribution for a Niho decimation, IEEE Trans. Inf. Theory, 63 (2017) 7206-7218.
\bibitem{YanLi2026} H.~Yan and K.~Li, A class of locally differentially 4-uniform power functions with Niho exponents, \emph{Designs, Codes and Cryptography} \textbf{94} (2026), article 211.
\end{thebibliography}
\end{document}